\documentclass[aps,prb,reprint,groupedaddress,longbibliography]{revtex4-2}
\usepackage{graphicx}
\usepackage{amsmath}  
\usepackage{bm}
\usepackage{newtxtext}
\usepackage{newtxmath}   
\usepackage{adjustbox} 
\makeatletter
\newcommand{\subsubsubsection}[1]{%
  \@startsection{paragraph}{4}{\z@}%
    {-0.55\baselineskip plus -0.12\baselineskip minus -0.06\baselineskip}%
    {0.18\baselineskip}%
    {\normalfont\normalsize\itshape}{#1}%
}
\makeatother

\begin{document}

  \title{Real-space origin of the electron--phonon interaction landscape in a layered polar-covalent MBene: Doping-dependent polaron signatures and transport}

	\author{Chinmaya Datt}
	\affiliation{Computational Quantum Materials Design Laboratory, Department of Applied Physics, Delhi Technological University, Delhi-110042, India}
	\author{Mukhtiyar Singh}
	\email{mukhtiyarsingh@dtu.ac.in} 
	\affiliation{Computational Quantum Materials Design Laboratory, Department of Applied Physics, Delhi Technological University, Delhi-110042, India}

	\date{\today}

\begin{abstract}
	Advances in density functional perturbation theory and long-range electrostatic models have enabled accurate \textit{ab initio} transport calculations in 2D materials. Yet the spatial relation of phonon-induced perturbing potentials to chemical bonding and bond distortions remains less explored. We undertake layer- and bond-resolved analyses of these potentials and electron--phonon interaction densities in the MBene $h$-Sc$_2$B$_2$O$_2$, comprising a covalent hexagonal B sheet between polar Sc--O layers. The Sc--O stretching longitudinal optical (LO) mode couples strongly to B-localized valence-band-edge states predominantly via the screened dipolar potential, reminiscent of interlayer coupling in van der Waals heterostructures. For the B--B stretching LO mode, broad maxima in potential magnitude with nearly uniform phase emerge within longitudinally stretched bonds, where screened dipolar lobes decay. Combining a spatial analysis of interference among bond contributions with electronic transition-density symmetries, we elucidate the contrasting directional dependence of intraband and interband coupling. Pronounced cancellation of beyond-dipolar bond contributions accounts for the much closer agreement of intraband coupling with the dipolar model for phonons propagating along the zigzag direction than for armchair propagation. By contrast, the particularly strong interband coupling for zigzag propagation arises almost entirely from these contributions, which interfere constructively. At 300~K, lattice thermal conductivity decreases by 33.4\% (6.0\%) for chemical potentials 0.1~eV inside the conduction (valence) band, with near-$\Gamma$ longitudinal acoustic (LA) phonon--electron scattering dominating under electron doping. Horizontal-mirror and threefold rotational symmetries distinguish forbidden intervalley channels from those admitting leading terms of zeroth or first order in a wave-vector expansion about the valley extrema. LA coupling remains large at $K$, where its MoS$_2$ counterpart vanishes by symmetry, and substantially exceeds the corresponding coupling in MoS$_2$ over an extended momentum range. Despite similar in-plane circular Sc and out-of-plane O motions, in-plane and out-of-plane matrix-element contributions reinforce for LA but nearly cancel for a transverse optical mode. Electronic spectral functions incorporating multiphonon contributions were obtained through time-domain exponentiation of the retarded cumulant, treating phonon emission and absorption on an equal footing. At intermediate electron doping, remarkably well-resolved Fr\"ohlich-polaron satellites from both LO modes appear on opposite sides of the quasiparticle peak. Further doping screens Fr\"ohlich coupling, accompanied by spectral-weight redistribution toward satellites associated with intervalley acoustic phonons suggestive of Holstein-polaron formation.
\end{abstract}
	\maketitle
	
\section{Introduction}
Over the past decade, productive feedback has emerged between experimental studies and \textit{ab initio} electron--phonon calculations. These theoretical frameworks \cite{Baroni2001_DFPT, Noffsinger2010, Giustino2017_EPI} provided the first insights on the extent of doping-induced reductions in lattice thermal conductivity ($\kappa_L$) in semiconductors near room temperature, a long-standing unresolved problem since the twentieth century \cite{Ziman2001,Liao2015_Combined,Liao2016,Sun2024_GaN,Liu2020_MoS2}. Concurrently, high-resolution angle-resolved photoemission spectroscopy (ARPES) studies revealed polaronic features, such as replica bands in doped anatase TiO$_2$ \cite{Moser2013} and valley-degenerate 2D semiconductors like MoS$_2$ \cite{Kang2018_NatMat}, that standard on-shell approximations failed to capture. These observations provided the impetus for developments beyond the lowest-order Fan--Migdal self-energy approximation, including many-body cumulant expansions and explicit accounting for Pauli blocking and carrier screening in doped systems \cite{Verdi2015_Polar,Verdi2017,nery2018quasiparticles,Antonius2020,Robinson2022,Kandolf2022}.

While the electron--phonon interaction (EPI) is well known to limit carrier mobility ($\mu$) in semiconductors, its impact on $\kappa_L$ historically received far less attention \cite{Ziman2001}. Studies demonstrating substantial EPI-driven $\kappa_L$ suppression in heavily $p$-doped Si \cite{Liao2015_Combined, Liao2016} prompted investigations in bulk metals like Mo \cite{Wen2020_Mo}, polar semiconductors like GaN \cite{Sun2024_GaN}, and 2D materials such as transition metal dichalcogenides (TMDCs) \cite{Liu2020_MoS2} and metallic MXenes \cite{Wang2022_MXene}. In semiconducting TMDCs, even relatively modest phonon--electron scattering has been shown to substantially reduce $\kappa_L$ owing to the intrinsically weak phonon--phonon scattering of acoustic modes ($10^{-2}$--$10^{-1}\text{ THz}$) \cite{Liu2020_MoS2}. These findings raise the question of the relative importance of (i) the intrinsic phonon--phonon scattering rates, (ii) the electronic nesting function, and (iii) the strength of EPI in determining the extent of doping-induced $\kappa_L$ reduction. Furthermore, in 2D semiconductors, such investigations have largely focused on monolayers comprising a single covalently bonded network. Layered systems with spatially separated covalent sublattices, such as MgB$_2$, are particularly interesting in this regard, given the exceptionally strong and anisotropic EPI observed in them.

Interfacial coupling and the doping-dependent evolution of polaronic spectra constitute two other aspects of contemporary interest in investigations of EPI in layered materials. ARPES studies of polaronic signatures in van der Waals (vdW) heterostructures such as graphene/h-BN \cite{Chen2018_NanoLett} and WSe$_2$/h-BN \cite{Jin2017_NatPhys} have provided indications of such coupling. However, establishing the interlayer nature of this coupling experimentally and elucidating its atomistic origin remain challenging. An intriguing question in this context is whether analogous coupling phenomena can manifest within a monolayer comprising spatially separated sublayers. In particular, phonon modes involving collective displacements confined to one sublayer could give rise to strong intersublayer EPI if the resulting perturbing potential couples appreciably to electronic transition densities localized almost entirely within an adjacent sublayer.

Recent advances in first-principles methodologies for EPI calculations in 2D materials, including the incorporation of Coulomb truncation in density functional perturbation theory (DFPT) and the development of analytical models for long-range electrostatic interactions, have enabled accurate Wannier--Fourier interpolation of electron--phonon coupling (EPC) matrix elements onto the dense momentum meshes required for carrier transport calculations \cite{Deng2021_Dipolar,Ponce2023_2D}. Yet the spatial characteristics of the phonon-induced perturbing potential $\Delta V_{\mathbf{q}\nu}(\mathbf{r})$ and their relation to chemical bonding and phonon-induced bond distortions remain less explored. A layer- and bond-resolved analysis of these potentials and the associated EPC densities could provide insights into the microscopic origin of such coupling phenomena.

Against this background, hexagonal MBenes represent a distinctive class of monolayers composed of spatially separated bonding networks. Specifically, $h$-Sc$_2$B$_2$O$_2$ comprises a covalently bonded hexagonal boron sheet, structurally analogous to that in MgB$_2$, sandwiched between polar Sc--O layers. The two types of bonding networks are separated by $\sim2$~\AA{}. Unlike most hexagonal MBenes, which are metallic or semimetallic, $h$-Sc$_2$B$_2$O$_2$ exhibits an indirect band gap associated with the depopulation of Sc $d$ and B antibonding $\pi^*$ bands upon oxygen functionalization~\cite{Khaledialidusti2021}.  The strong spatial confinement of valence-band-edge states to the central B sheet, the large Born effective charges (BECs) of Sc and O, and phonon modes involving displacements largely confined to sublayers with distinct bonding environments (Secs.~\ref{subsec:structure_stability_macroscopic_responce} and \ref{subsubsec:interfacial_EPI}) permit a comparative investigation of intersublayer and intrasublayer EPI. The valence- and conduction-band edges also differ markedly in their orbital character and momentum-space distribution. The two $\Gamma$-centered hole pockets derive predominantly from B $(p_x,p_y)$ orbitals, whereas the electron pockets at $K$ and $K'$ have contributions from B $p_z$, Sc $(d_{xz},d_{yz})$, and O $p_z$ orbitals. These contrasting electronic structures enable us to examine the microscopic origin of interband coupling between the two valence bands and intervalley coupling between the conduction-band valleys within the same material.

We undertake a layer- and bond-resolved analysis of the phonon-induced perturbing potentials and complex EPC densities in this monolayer, comparing the DFPT potentials with those obtained from the screened dipolar model. The spatial integral of the EPC density, given by the product of the electronic transition density and $\Delta V_{\mathbf q\nu}(\mathbf r)$, yields the EPC matrix element $g_{mn\nu}(\mathbf k,\mathbf q)$. We address the following questions. (i) Can lattice motion largely confined to the outer Sc--O layers couple strongly to valence-band-edge states concentrated in the central B sheet, as in interlayer coupling across vdW interfaces, and to what extent is this coupling accounted for by the screened dipolar potential? (ii) What is the relation between the microscopic features of the perturbing potential not captured by the screened dipolar model and phonon-induced distortions of individual B--B bonds? Can symmetry and interference considerations account for the contrasting directional dependence of intraband and interband coupling that we find for phonons propagating along the armchair and zigzag directions ($\mathbf q\parallel\Gamma M$ and $\mathbf q\parallel\Gamma K$, respectively; Sec.~\ref{subsubsec:smallq_EPI})? (iii) Monolayer MoS$_2$, whose intervalley acoustic coupling underlies the Holstein-polaron signatures observed in surface-doped samples \cite{Kang2018_NatMat}, shares the $D_{3h}$ point group of $h$-Sc$_2$B$_2$O$_2$. While the intervalley longitudinal acoustic (LA) coupling in MoS$_2$ vanishes by symmetry at $K$ and increases away from it, we find strong intervalley LA coupling at and around $K$ in $h$-Sc$_2$B$_2$O$_2$. What is the microscopic origin of this strong intervalley LA coupling? In particular, why is the EPC magnitude for the $K'\to K$ transition nearly 30 times as large for LA as for the third transverse optical (TO$_3$) mode, given their common $E'$ symmetry at $K$ and similar patterns of in-plane Sc and out-of-plane O displacements?

We further investigate $\mu$, phonon linewidths, and the doping-induced reduction in $\kappa_L$. Electronic spectral functions calculated within the cumulant formalism reveal well-resolved Fr\"ohlich-polaron satellites associated with both longitudinal optical (LO) stretching modes. We examine how carrier screening of the long-range Fr\"ohlich interaction with increasing electron concentration modifies the quasiparticle (QP) dispersion and redistributes spectral weight towards intervalley acoustic phonon satellites, suggestive of Holstein-polaron formation. Experimental considerations, including excitation schemes and spectroscopic probes, are discussed in Sec.~SIX of the Supplemental Material.

\section{Computational Details}
\label{sec:computational_details}
We performed density functional theory (DFT) calculations with \textsc{Quantum ESPRESSO} \cite{QE}, using the Perdew--Burke--Ernzerhof (PBE) generalized-gradient functional \cite{PBE} and fully relativistic optimized norm-conserving Vanderbilt (ONCV) pseudopotentials from SG15 \cite{SCHLIPF201536}. Spin-orbit coupling was neglected following benchmarks indicating negligible corrections \cite{Khaledialidusti2021}. The out-of-plane lattice parameter was set to 30~\AA, and the two-dimensional Coulomb truncation scheme of Sohier \textit{et al.}~\cite{Sohier2017_DFPT} was employed. Plane-wave energy cutoffs of 80 and 320~Ry were used for the wavefunctions and charge density, respectively. Structural relaxation was performed using a $\Gamma$-centered $11\times11\times1$ $k$-point mesh, with convergence thresholds of $10^{-6}$~Ry for the total energy and $10^{-4}$~Ry/Bohr for the atomic forces.

DFPT and EPC calculations used a reduced 38.2~Ry cutoff with lattice vectors fixed to the relaxed 80~Ry, 0~GPa structure, avoiding spurious geometry changes associated with basis-set Pulay stress \cite{Pulay1969, Francis1990, Kresse1996}. The electronic band topology, phonon dispersion, nonanalytic behavior of the LO phonon dispersion near $\Gamma$, and $\Delta V_{\mathbf q\nu}(\mathbf{r})$ obtained with the reduced cutoff were in good agreement with those obtained at 80~Ry. The phonon dispersions are compared in Fig.~S3 of the Supplemental Material, with differences in the zone-center optical phonon frequencies below 0.3~THz.

Coarse-grid wavefunctions were evaluated on a $\Gamma$-centered $35\times35\times1$ $\mathbf{k}$-mesh, and DFPT dynamical matrices and perturbing potentials $\Delta V_{\mathbf q\nu}(\mathbf{r})$ on a $7\times7\times1$ $\mathbf{q}$-mesh. Using 34 maximally localized Wannier functions with initial Sc ($s,p,d$), B ($s,p$), and O ($s,p$) projections, EPW \cite{Ponce2016} yielded electron--phonon matrix elements $g_{mn\nu}(\mathbf{k}, \mathbf{q})$, Fan--Migdal electron self-energies $\Sigma_{n\mathbf{k}}(\omega, T)$, and non-adiabatic phonon linewidths $\Gamma_{\mathbf{q}\nu}(T)$. Brillouin zone (BZ) integrations over the internal momenta in Eqs.~\eqref{eq:fan_migdal_self_energy} and \eqref{eq:phonon_on_shell_damping} used dense $70\times70\times1$ $\mathbf{q}$- and $60\times60\times1$ $\mathbf{k}$-meshes, respectively. A rigid scissor shift of 0.5355~eV was applied to the PBE conduction bands to reproduce the fundamental bandgap obtained from HSE06 hybrid-functional calculations~\cite{HSE06} performed using VASP. Free-carrier screening was treated within the rigid-band and random-phase approximations using the wave-vector-dependent Lindhard dielectric function, $\epsilon_{\text{L}}(\mathbf{q})$, as implemented in EPW.

The intrinsic phonon--phonon (ph-ph) scattering rates were calculated using \textsc{phono3py}~\cite{Togo2023, Togo2015_phono3py, Sangeeta2024_Li2MN2, Sangeeta2024_YX}. Second- and third-order interatomic force constants were obtained from atomic forces calculated using VASP~\cite{Kresse1996} for displaced $4\times4\times1$ supercell configurations, employing the PBE exchange-correlation functional and a plane-wave kinetic energy cutoff of 520~eV. The doping-dependent phonon--electron (ph-el) scattering rates were evaluated using EPW in the on-shell approximation [Eq.~\eqref{eq:phonon_on_shell_damping}]. The total phonon relaxation times entering the calculation of $\kappa_L$ were obtained using Matthiessen's rule ($\tau^{-1}=\tau_{\text{ph-ph}}^{-1}+\tau_{\text{ph-el}}^{-1}$). Further computational details are provided in Sec.~SV of the Supplemental Material.

The chemical potentials as functions of temperature and carrier concentration were determined using \textsc{BoltzTraP2}~\cite{Madsen2018}. For mobility calculations within the relaxation-time approximation, the electronic bands and state-resolved electron--phonon scattering rates obtained using EPW on a $70\times70\times1$ $\mathbf{k}$-mesh were interpolated onto meshes exceeding $150\times150\times1$ using \textsc{BoltzTraP2}. For $\kappa_L$, we solved the linearized Peierls--Boltzmann transport equation on a uniform $60\times60\times1$ $\mathbf{q}$-mesh. We evaluated carrier concentrations at fixed chemical potentials for $\kappa_L$, but determined chemical potentials at fixed concentrations for the polaron spectra.

The polaron spectral functions, $A_c(\mathbf{k},\omega)$, were calculated using the retarded cumulant Green's function formalism \cite{Story2014, Verdi2017}:
\begin{equation}
	G_c(\mathbf{k}, t) = -i \Theta(t) e^{-i\varepsilon_{n\mathbf{k}}t/\hbar} e^{C(\mathbf{k}, t)}
\end{equation}
where $\Theta(t)$ is the Heaviside step function, $\varepsilon_{n\mathbf{k}}$ is the bare electronic band energy, and the cumulant is constructed from the Fan--Migdal self-energy $\Sigma_{n\mathbf{k}}(\omega)$:
\begin{equation}
	C(\mathbf{k}, t) = \frac{1}{\pi} \int_{-\infty}^{\infty} d\omega \, \text{Im}\,\Sigma_{n\mathbf{k}}(\varepsilon_{n\mathbf{k}}+\omega) \frac{e^{-i\omega t/\hbar} + i\omega t/\hbar - 1}{\omega^2}
\end{equation}
The cumulant spectral function is obtained by Fourier transformation:
\begin{equation}
	A_c(\mathbf{k}, \omega) = -\frac{1}{\pi\hbar} \text{Im} \int_{-\infty}^{\infty} dt \, e^{i\omega t/\hbar} G_c(\mathbf{k}, t) e^{-\eta |t|/\hbar}
\end{equation}
We construct the retarded cumulant from the finite-temperature Fan--Migdal self-energy, retaining both its greater and lesser components. This permits a unified description of electron-addition and electron-removal spectral features as the chemical potential evolves with carrier concentration. Direct evaluation of the cumulant exponential in the time domain retains higher-order satellite contributions without truncating the expansion at a finite order. Further numerical details are provided in Sec.~SII.A of the Supplemental Material.

To resolve the spatial origins of EPC, we constructed cross-sectional maps of the DFPT perturbing potential $\Delta V_{\mathbf q\nu}(\mathbf{r})$ and the complex EPC density $\rho_{mn\nu}(\mathbf{k},\mathbf{q};\mathbf{r})$. Here, $\Delta V_{\mathbf q\nu}(\mathbf{r})$ denotes the self-consistent Kohn--Sham potential perturbation associated with phonon mode $\nu$ at wavevector $\mathbf{q}$. The EPC density is defined as:
\begin{equation}
	\rho_{mn\nu}(\mathbf{k}, \mathbf{q}; \mathbf{r}) = \psi_{m,\mathbf{k}+\mathbf{q}}^*(\mathbf{r}) \, \Delta V_{\mathbf q\nu}(\mathbf{r}) \, \psi_{n,\mathbf{k}}(\mathbf{r})
	\label{eq:epc_density}
\end{equation}
where $\psi_{n,\mathbf{k}}(\mathbf{r})$ and $\psi_{m,\mathbf{k}+\mathbf{q}}(\mathbf{r})$ are the initial and final Bloch wavefunctions, respectively. The EPC matrix element is recovered by integrating the complex density over a unit cell $\Omega$:
\begin{equation}
	g_{mn\nu}(\mathbf{k}, \mathbf{q}) = \int_{\Omega} \rho_{mn\nu}(\mathbf{k}, \mathbf{q}; \mathbf{r}) \, d\mathbf{r}
	\label{eq:matrix_element}
\end{equation}

To resolve the in-plane dipolar contribution to $\Delta V_{\mathbf q\nu}(\mathbf r)$, we constructed the screened dipolar potential $\Delta V_{\mathbf q\nu}^{2D,\mathrm{dip}}(\mathbf r)$ using the quasi-two-dimensional representation of Deng \textit{et al.}~\cite{Deng2021_Dipolar}, incorporating the range-separated dielectric screening described by Poncé \textit{et al.}~\cite{Ponce2023_2D} and Lee \textit{et al.}~\cite{Lee2023_EPW}. The perturbing potentials $\Delta V_{\mathbf q\nu}(\mathbf r)$ and $\Delta V_{\mathbf q\nu}^{2D,\mathrm{dip}}(\mathbf r)$ were scaled by matching the resulting EPC magnitudes to the corresponding EPW values of $|g_{\mathrm{total}}|$ and $|g_{\mathrm{long}}|$, respectively. Owing to the sensitivity of the normalization to small matrix-element magnitudes resulting from spatial cancellation in LO$_5$ interband coupling, the corresponding HVB$_1\to$HVB$_1$ matrix elements at the same $\mathbf k$ and $\mathbf q$ were used as references for the screened dipolar potential in both directions and for the DFPT potential along $\Gamma\rightarrow M$. The analytical formulation of $\Delta V_{\mathbf q\nu}^{2D,\mathrm{dip}}(\mathbf r)$ is presented in Appendix~\ref{sec:dipolar_reconstruction}, while the numerical implementation and the postprocessing procedures employed in the real-space analysis and visualization are described in Secs.~SVI.B and SVI.C of the Supplemental Material.

The explicit dependence on the atomic out-of-plane coordinates and retention of nonzero in-plane reciprocal lattice vectors $\mathbf G_\parallel$ allow the dipolar potential to be resolved both across the constituent atomic layers and within individual atomic planes.
While the Born effective charge tensor $\mathbf Z_\kappa^*$ of atom $\kappa$ accounts for the polarization induced by its displacement, the representation in terms of atomic dipoles does not capture the microscopic spatial distribution of the induced charge \cite{Baroni2001_DFPT,Giustino2017_EPI,Ponce2023_2D}. We examined the contributions beyond the screened dipolar approximation through the complex residual
\begin{equation}
	\Delta V_{\mathbf q\nu}^{\mathrm{res}}(\mathbf r)\equiv\Delta V_{\mathbf q\nu}(\mathbf r)-\Delta V_{\mathbf q\nu}^{2D,\mathrm{dip}}(\mathbf r).
	\label{eq:residual_potential}
\end{equation}
The corresponding dipolar and residual EPC densities, $\rho_{mn\nu}^{2D,\mathrm{dip}}$ and $\rho_{mn\nu}^{\mathrm{res}}$, were obtained by substituting $\Delta V_{\mathbf q\nu}^{2D,\mathrm{dip}}$ and $\Delta V_{\mathbf q\nu}^{\mathrm{res}}$, respectively, into Eq.~\eqref{eq:epc_density}. The matrix element obtained using $\Delta V_{\mathbf q\nu}^{\mathrm{res}}$ corresponds to the difference between the DFPT and screened dipolar matrix elements, allowing us to examine microscopic features of the perturbing potential not captured by the screened dipolar description.

To resolve the contributions from different atomic layers, we evaluated the planar-integrated complex EPC density $I_{mn\nu}(\mathbf{k},\mathbf{q};z)$. Integration over the in-plane unit-cell area $A$ yields
\begin{equation}
	\begin{split}
		I_{mn\nu}(\mathbf{k}, \mathbf{q}; z) = \int_{A} \psi_{m,\mathbf{k}+\mathbf{q}}^*(\mathbf{r}_{\parallel}, z) \, \Delta V_{\mathbf q\nu}(\mathbf{r}_{\parallel}, z) \\ \psi_{n,\mathbf{k}}(\mathbf{r}_{\parallel}, z) \, d^2\mathbf{r}_{\parallel}
	\end{split}
\end{equation}
The total coupling matrix element is exactly recovered by integrating $I_{mn\nu}$ along $z$: $g_{mn\nu}(\mathbf{k}, \mathbf{q}) = \int I_{mn\nu}(\mathbf{k}, \mathbf{q}; z) \, dz$. We examine the spatial distribution of EPC contributions along $z$ using $I_{mn\nu}(\mathbf{k},\mathbf{q};z)$ and resolve their microscopic in-plane structure using maps of $\rho_{mn\nu}(\mathbf{k},\mathbf{q};\mathbf r)$ at selected $z$ coordinates.

Complete mathematical formulations for transport, self-energies, and potential extraction are detailed in Appendix~\ref{sec:appendix_theory}.

\section{Results}
\subsection{Structure, Stability, and Macroscopic Response Properties}
\label{subsec:structure_stability_macroscopic_responce}

\begin{figure}[htbp]
	\centering
	\includegraphics[width=0.8\linewidth]{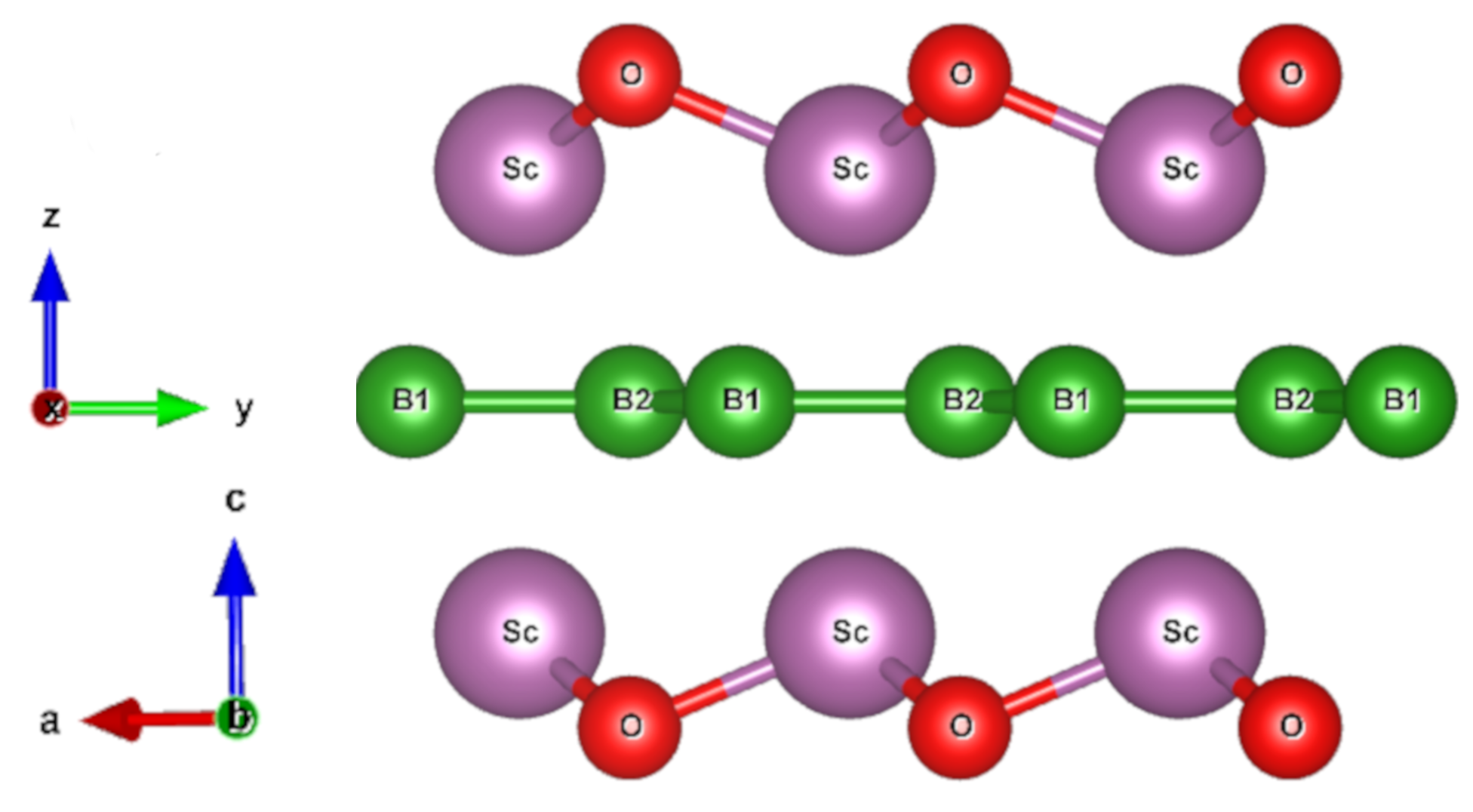}
	\caption{Projection of the ball-and-stick model for $h$-Sc$_{2}$B$_{2}$O$_{2}$ about the $b$-axis.}
	\label{fig:crystal_structure}
\end{figure}

\begin{figure}[htbp]
	\centering
	\includegraphics[width=\linewidth]{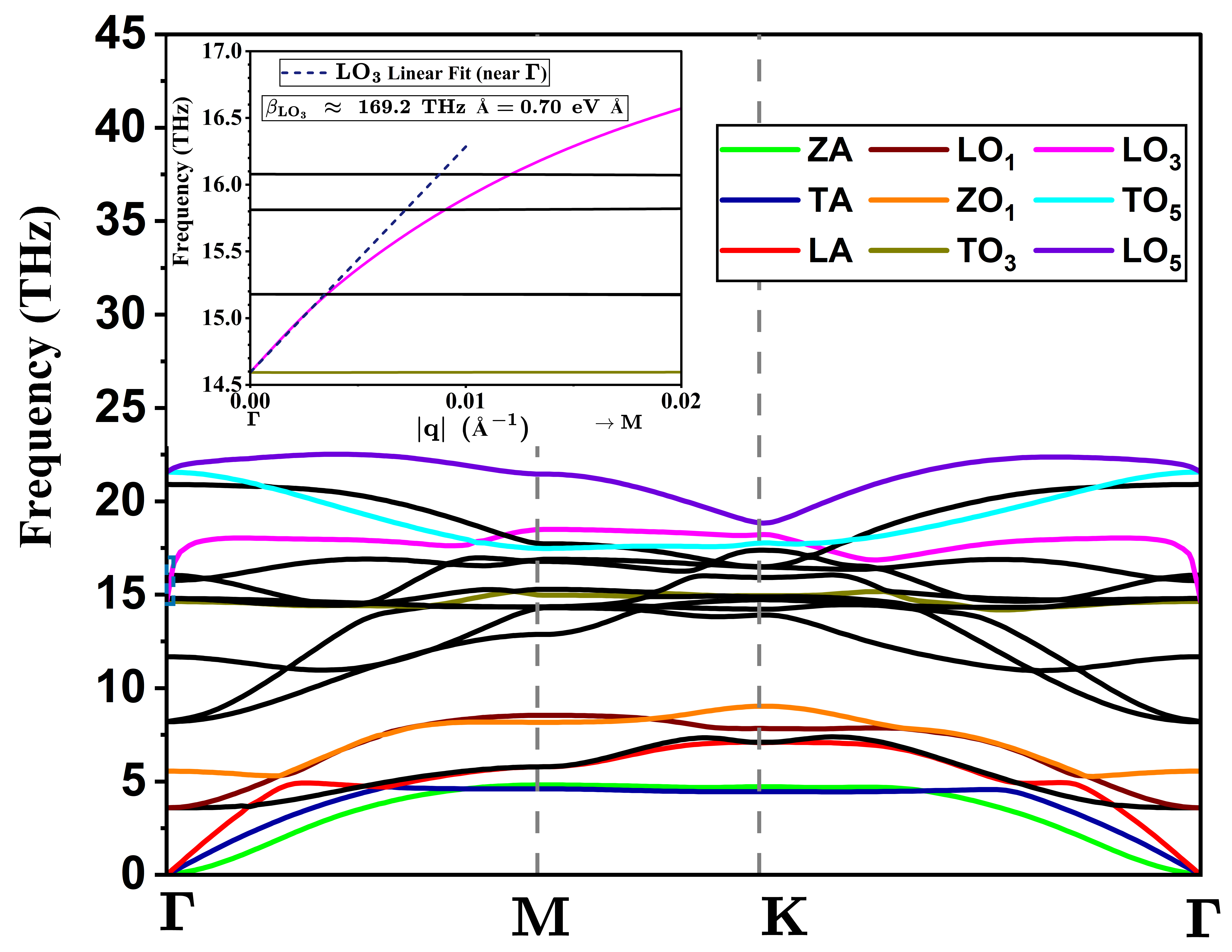}
	\caption{Phonon dispersion for $h$-Sc$_2$B$_2$O$_2$ monolayer along the high-symmetry path of the Brillouin zone. ZA, TA, and LA denote the out-of-plane, transverse, and longitudinal acoustic modes, respectively, and ZO, TO, and LO denote the out-of-plane, transverse, and longitudinal optical modes, respectively. The inset shows a magnified view of the LO$_3$ and nearby optical branches near $\Gamma$, together with a linear fit to the LO$_3$ dispersion near $\Gamma$ along the $\Gamma\rightarrow M$ direction over $|q|\leq0.02~\text{\AA}^{-1}$. The small dashed blue box near $15$~THz in the main panel marks the corresponding region in the full dispersion.}
	\label{phonon_dispersion}
\end{figure}

Monolayer $h$-Sc$_2$B$_2$O$_2$ has non-centrosymmetric hexagonal symmetry $P\bar{6}m2$ ($D_{3h}$), with a central MgB$_2$-like B honeycomb between two Sc--O layers (Fig.~\ref{fig:crystal_structure}). The absence of imaginary phonon frequencies throughout the BZ (Fig.~\ref{phonon_dispersion}) and the preservation of the structure in \textit{ab initio} molecular dynamics simulations up to 850~K (Fig.~S1, Supplemental Material) indicate dynamical stability and structural stability at elevated temperatures.

The calculated electronic band structure exhibits an indirect band gap of 0.508~eV (Fig.~S2, Supplemental Material), associated with the depopulation of Sc $d$ and B antibonding $\pi^*$ bands upon oxygen functionalization~\cite{Khaledialidusti2021}. The lowest conduction band (LCB) has its conduction band minimum (CBM) at $K$, with an effective mass of $m_e^*=0.80\,m_0$. The symmetry-degenerate valence band maximum (VBM) at $\Gamma$ splits along lower-symmetry directions into light-hole ($m_{h1}^*=-0.20\,m_0$) and heavy-hole ($m_{h2}^*=-0.35\,m_0$) subbands, both derived from in-plane B-$p_{x,y}$ orbitals.

The material exhibits an anisotropic high-frequency dielectric response ($\epsilon_{\parallel}=3.56$, $\epsilon_{\perp}=1.21$) and anomalously large in-plane BECs for Sc ($Z_{\parallel}^*\approx3.94$) and O ($Z_{\parallel}^*\approx-3.33$).

Among the low- to intermediate-frequency optical branches (LO$_1$--LO$_4$, below 16~THz at $\Gamma$), LO$_1$ and LO$_4$ belong to the $E''$ representation, with mirror-antisymmetric in-plane displacements causing cancellation of the dipolar contributions from the upper and lower Sc--O layers. For the weakly infrared-active $E'$ LO$_2$ mode ($\sim8.85$~THz), B$_1$ and B$_2$ move in phase, opposite to the smaller Sc--O displacements. Their opposite BECs lead to largely compensating dipolar contributions, yielding a small mode effective charge ($Z_{\mathrm{mode}}^*=0.65\,e$) and a correspondingly small slope of the LO$_2$ dispersion near $\Gamma$ ($\beta=2.18~\mathrm{THz}\,\text{\AA}$). In contrast, the mirror-even $E'$ LO$_3$ (Sc--O stretching) and LO$_5$ (B--B stretching) modes possess large mode effective charges. The strong nonanalytic contribution raises the LO$_3$ frequency to $\sim17.3$~THz at $|q|\sim0.05~\text{\AA}^{-1}$. Their EPC mechanisms are examined in Sec.~\ref{subsec:EPI_details}.

\subsection{Electron--Phonon Interaction}
\label{subsec:EPI_details}

The EPC matrix element is given by the overlap integral between the electronic transition density $S_{mn}(\mathbf{k},\mathbf{q};\mathbf{r})=\psi_{m,\mathbf{k}+\mathbf{q}}^*(\mathbf{r})\psi_{n,\mathbf{k}}(\mathbf{r})$ and $\Delta V_{\mathbf q\nu}(\mathbf{r})$. For the EPC to be large, the transition density must overlap with regions where $|\Delta V_{\mathbf q\nu}(\mathbf{r})|$ is large. Furthermore, when the EPI contributions are localized near multiple atomic planes, their relative phases must be such that destructive interference does not substantially suppress the total coupling. We examine representative transitions between states on constant-energy contours within 0.1~eV of the band edges. For the intravalley processes, We choose momentum transfers along the two inequivalent high-symmetry directions, $\Gamma\rightarrow M$ and $\Gamma\rightarrow K$ (armchair and zigzag, respectively), as commonly employed in investigations of the directional dependence of EPC in hexagonal 2D materials~\cite{Ponce2023_2D}. The real-space analysis is equally applicable to inelastic transitions. The Fermi surfaces and representative scattering vectors are shown in Fig.~S8 of the Supplemental Material. The results are organized into three subsections: (1) Interlayer electron--phonon coupling between B-plane-localized highest valence band (HVB) states and the Sc--O stretching $E'$ $\mathrm{LO}_{3}$ mode, (2) long- and short-range electron--phonon coupling at small momentum: real-space structure and mode selectivity, and (3) Intervalley LA coupling between the $K$ and $K'$ valleys.

\subsubsection{Interlayer electron--phonon coupling between B-plane-localized HVB states and the Sc--O stretching $E'$ $\mathrm{LO}_{3}$ mode}
\label{subsubsec:interfacial_EPI}

For the LO$_3$ mode, the in-plane displacements of Sc and O atoms are $\pi$ out of phase, whereas corresponding atoms in the two mirror-related Sc--O sublayers on either side of the B sheet move in phase. Together with the substantial in-plane BECs of Sc and O, this displacement pattern yields a large mode effective charge ($Z_{\mathrm{mode},x}^*\simeq6.54\,e$). The long-wavelength slope of the LO$_3$ dispersion along $\Gamma\rightarrow M$, $\beta_{\mathrm{LO}_3}\simeq169.2~\mathrm{THz}\,\text{\AA}\simeq0.70~\mathrm{eV}\,\text{\AA}$, exceeds the corresponding slopes of LO$_2$ and LO$_5$ by factors of approximately 78 and 17, respectively. Notably, this slope is approximately 2.9 and 3.3 times the corresponding slopes of the LO branches in the strongly polar monolayers h-BN (B--N stretching, 41.6~THz at $\Gamma$) and In$_2$S$_2$ (7.82~THz at $\Gamma$), respectively. The reference slopes were obtained from the first-principles values of the dipole--dipole interaction strength parameters and zone-center optical phonon frequencies reported by Sohier \textit{et al.}~\cite{Sohier2017_NanoLett}. This exceptionally large LO dispersion slope anticipates a substantial long-wavelength Fr\"ohlich interaction.

\begin{figure*}[htbp]
	\centering
	\includegraphics[width=0.9\textwidth]{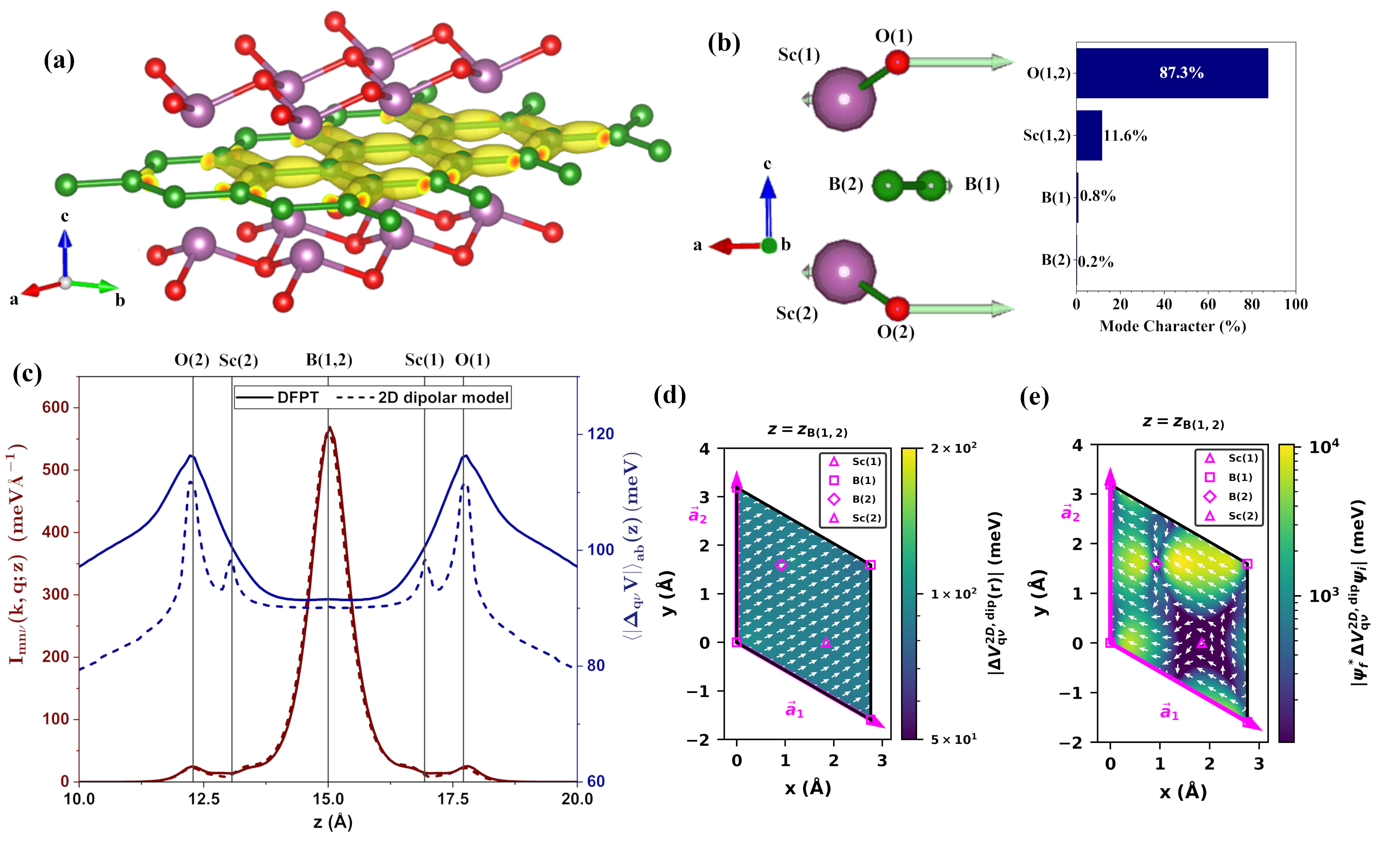}
	\caption{Interlayer electron--phonon coupling between B-localized HVB states and the Sc--O stretching $E'$ LO$_3$ mode. (a) HVB-edge partial charge density within $0.09$~eV below the VBM (isosurface: $1.76\times10^{-2}~e\,\text{\AA}^{-3}$). (b) LO$_3$ displacement at $\Gamma$ (unit-normalized, left) and atom-resolved mode character summed over equivalent atoms (right). (c) $I_{mn\nu}(\mathbf k,\mathbf q;z)$ and $\langle|\Delta V_{\mathbf q\nu}(\mathbf r_{\parallel},z)|\rangle_A$ for $\mathbf q^{(1)}_{\mathrm{HVB}_1,\parallel\Gamma\rightarrow M}$ at $E_F=E_{\mathrm{HVB}}-0.1$~eV: DFPT (solid) and screened 2D dipolar model (dashed). (d) Dipolar $\Delta V^{\mathrm{2D,dip}}_{\mathbf q\nu}(\mathbf r)$ at the B plane. (e) Complex EPC density $\rho_{mn\nu}$ for the transition in (c), at the B plane. In (d,e), color indicates magnitude and arrows indicate relative complex phase. Additional spatial analysis is presented in Sec.~SVI.D of the Supplemental Material.}
\label{fig:spatial_filtering_microscopics}
\end{figure*}

The HVB-edge electronic states are concentrated predominantly within the central B sheet [Fig.~\ref{fig:spatial_filtering_microscopics}(a)], whereas the atomic displacements associated with the LO$_3$ mode are concentrated in the outer Sc--O layers [Fig.~\ref{fig:spatial_filtering_microscopics}(b)]. Coupling between electronic states in one layer and phonon modes primarily associated with another has been investigated in graphene/h-BN, FeSe/SrTiO$_3$, and TMDC/h-BN heterostructures~\cite{Chen2018_NanoLett,Yang2024_FeSe_STO,Jin2017_NatPhys,Gatti2026_TMD_hBN}. In the present case, such coupling arises between spatially separated bonding networks within a single monolayer.

We choose an intraband transition within the $\Gamma$-centered heavy-hole Fermi pocket (HVB$_1$) at $E_F=E_{\mathrm{HVB}}-0.1$~eV, with a momentum transfer along $\Gamma\rightarrow M$ (parallel to a B--B bond direction) of magnitude $|\mathbf q|\approx0.05~\text{\AA}^{-1}$, corresponding to approximately 28\% of the Fermi-pocket diameter along this direction. Fig.~\ref{fig:spatial_filtering_microscopics}(c) compares $\langle|\Delta V_{\mathbf q\nu}|\rangle_A$ and $I_{mn\nu}(\mathbf k,\mathbf q;z)$ for DFPT and the screened dipolar model, where $\langle\cdot\rangle_A$ denotes averaging over the in-plane unit-cell area.

Both $\langle|\Delta V_{\mathbf q\nu}|\rangle_A(z)$ and $\langle|\Delta V^{\mathrm{2D,dip}}_{\mathbf q\nu}|\rangle_A(z)$ peak at the mirror-symmetric O planes and approach a broad plateau around the B plane, where their magnitudes (90--92~meV) are reduced by approximately 20\% of the O-plane maxima. The corresponding 2D maps [Fig.~\ref{fig:spatial_filtering_microscopics}(d) and Fig.~S10, Supplemental Material] reveal a nearly uniform in-plane lattice-periodic part of $\Delta V_{\mathbf q\nu}$ near the B plane, as expected from the screened dipolar model, with only relatively small deviations from $\Delta V^{\mathrm{2D,dip}}_{\mathbf q\nu}$, predominantly confined to a narrow arc-shaped region at a radial distance of $\sim0.3$--$0.4$~\AA{} from the B(2) atom beneath the O sites. The close agreement between $\langle|\Delta V_{\mathbf q\nu}|\rangle_A(z)$ and $\langle|\Delta V_{\mathbf q\nu}^{2D,\mathrm{dip}}|\rangle_A(z)$ at the Sc and O planes indicates that the screened dipolar approximation provides a good description of the perturbing potential in the vicinity of the atoms constituting the more ionic Sc--O bonding network. Indeed, the spatial maps in Figs.~S10 and S11 of the Supplemental Material show that the screened dipolar model reproduces the characteristic lobes and their relative phases, with more pronounced deviations in the interstitial regions between the Sc and O planes.

The $|I_{mn\nu}(\mathbf k,\mathbf q;z)|$ peaks within approximately 0.04~\AA\ of the B plane, with a full width at half maximum (FWHM) of about 0.9~\AA. Approximately 85\% of $\int dz\,|I_{mn\nu}(\mathbf k,\mathbf q;z)|$ lies within 1~\AA\ on either side of the B plane, and 94\% lies between the Sc planes (Table~S6, Supplemental Material).  The close agreement between the DFPT and screened dipolar profiles of $I_{mn\nu}(\mathbf k,\mathbf q;z)$ [Fig.~\ref{fig:spatial_filtering_microscopics}(c)] can thus be understood from the spatial distribution of $S_{mn}$ (Fig.~S12, Supplemental Material). The transition density is concentrated near the B plane, where the lattice-periodic parts of $\Delta V_{\mathbf q\nu}$ and $\Delta V^{\mathrm{2D,dip}}_{\mathbf q\nu}$ agree closely in magnitude and phase, and has little weight in the regions between the Sc and O planes approaches $|\psi_{n,\mathbf k}|^2$ (up to an arbitrary global phase factor), and its phase

The momentum dependence of $|g_{\mathrm{total}}|$ and $|g_{\mathrm{long}}|$ in Fig.~\ref{fig:smallq_EPC_comparison}(a) and Fig.~S9 of the Supplemental Material shows close agreement between the two quantities for LO$_3$-mediated intraband transitions within both HVB$_1$ and HVB$_2$. For the representative Fermi-surface transition examined above, we obtain $|g_{\mathrm{total}}|=655.55$~meV and $|g_{\mathrm{long}}|=648.76$~meV, differing by approximately 1.04\% of $|g_{\mathrm{total}}|$. These results establish the predominantly dipolar origin of the strong LO$_3$ interlayer coupling.

\subsubsection{Electron--phonon coupling beyond the screened dipolar approximation at small momentum: real-space structure and directional dependence}
\label{subsubsec:smallq_EPI}

The predominantly dipolar origin of $\mathrm{LO}_{3}$ coupling established in Sec.~\ref{subsubsec:interfacial_EPI} is reflected in the close agreement between $|g_{\mathrm{total}}|$ and $|g_{\mathrm{long}}|$ for HVB intraband scattering along both $\Gamma\rightarrow M$ and $\Gamma\rightarrow K$ [Fig.~\ref{fig:smallq_EPC_comparison}(a); see also Fig.~S9 of the Supplemental Material for HVB$_2$]. In contrast, the $\mathrm{LO}_{5}$ displacement pattern combines a polar response, arising from the opposite BECs of the inequivalent B atoms and their relative displacements, with direct deformation of the covalent B--B network hosting the HVB states. The appreciable differences between $|g_{\mathrm{total}}|$ and $|g_{\mathrm{long}}|$ for $\mathrm{LO}_{5}$ motivate an examination of its bond-resolved perturbing potential and the symmetry of the intraband and interband transition densities. 

Unlike the HVB states, the LCB wavefunctions have appreciable weight in regions flanking the B plane and near the outer atomic layers. Fig.~\ref{fig:smallq_EPC_comparison}(b) reveals very weak ZA coupling, consistent with $\sigma_h$ symmetry, and pronounced direction-dependent differences between $|g_{\mathrm{total}}|$ and $|g_{\mathrm{long}}|$ for TA and LA. Substantial LA coupling persists even along $\Gamma\rightarrow K$, where $D_{3h}$ symmetry suppresses the leading longitudinal piezoelectric response \cite{Kaasbjerg2013_Acoustic}.

\begin{figure*}[t]
	\centering
	\includegraphics[width=0.95\textwidth]{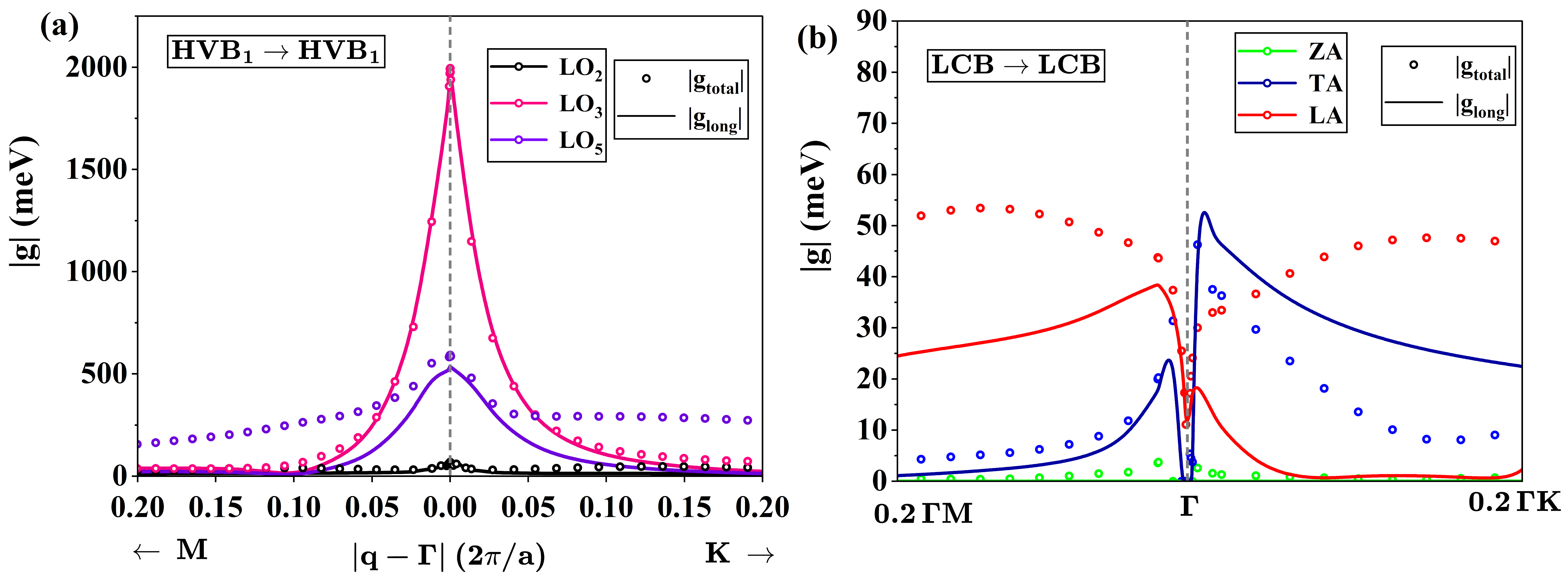}
	\caption{Momentum dependence of $|g_{\mathrm{total}}|$ (open circles) and $|g_{\mathrm{long}}|$ (solid curves) along $\Gamma\rightarrow M$ and $\Gamma\rightarrow K$. (a) HVB$_1\rightarrow$HVB$_1$ intraband scattering mediated by the polar $\mathrm{LO}_{2}$, $\mathrm{LO}_{3}$, and $\mathrm{LO}_{5}$ modes. (b) LCB intraband scattering mediated by the ZA, TA, and LA acoustic modes. The vertical dashed lines mark $\Gamma$. The horizontal coordinate gives the distance from $\Gamma$ along the respective directions, in units of $2\pi/a$.}
	\label{fig:smallq_EPC_comparison}
\end{figure*}

\subsubsubsection{LO$_5$ coupling: Phonon-induced bond distortions, contributions to $\Delta V_{\mathbf q\nu}$ beyond the screened dipolar approximation, and pronounced directional anisotropy of EPC}

\begin{figure*}[htbp]
	\centering
	\includegraphics[width=0.9\textwidth]{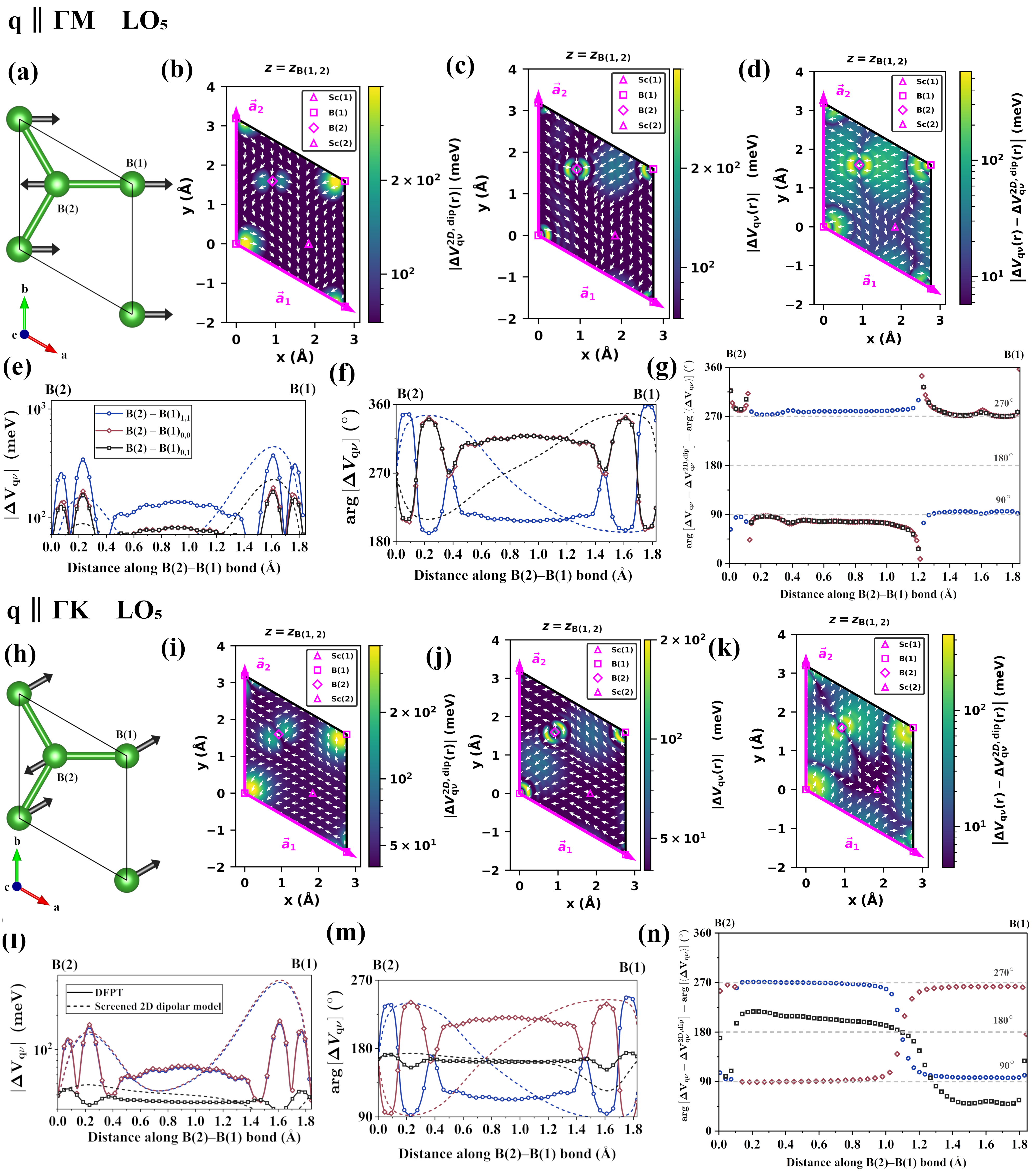}
	\caption{Spatial variation of $\Delta V_{\mathbf q\nu}$ and its dipolar and residual components for the LO$_5$ mode at $z=z_{\mathrm{B}(1,2)}$, for $\mathbf q\parallel\Gamma\rightarrow M$ (a--g) and $\mathbf q\parallel\Gamma\rightarrow K$ (h--n), with $|\mathbf q|\simeq0.05$~\AA$^{-1}$. (a,h) B--B stretching patterns. (b,i) $|\Delta V^{2D,\mathrm{dip}}_{\mathbf q\nu}|$; (c,j) $|\Delta V_{\mathbf q\nu}|$; (d,k) $|\Delta V^{\mathrm{res}}_{\mathbf q\nu}|$. Arrows indicate relative complex phases. (e,l) Profiles of $|\Delta V_{\mathbf q\nu}|$ (solid) and $|\Delta V^{2D,\mathrm{dip}}_{\mathbf q\nu}|$ (dashed) along the B--B bonds, on logarithmic scales. (f,m) Corresponding profiles of $\arg[\Delta V_{\mathbf q\nu}]$ and $\arg[\Delta V^{2D,\mathrm{dip}}_{\mathbf q\nu}]$. (g,n) Profiles of $\Delta\phi_{\mathbf q\nu}$, the phase of $\widetilde{\Delta V}^{\mathrm{res}}_{\mathbf q\nu}$ relative to that of $B_{0,\mathbf q\nu}(z)$. $\mathrm{B}(1)_{m,n}$ denotes the atom translated by $m\mathbf a_1+n\mathbf a_2$.}
	\label{fig:LO5_realspace}
\end{figure*}

To investigate the microscopic origin of the differences between $|g_{\mathrm{total}}|$ and $|g_{\mathrm{long}}|$ for the LO$_5$ mode in Fig.~\ref{fig:smallq_EPC_comparison}(a), we examine $\Delta V_{\mathbf q\nu}(\mathbf r)$ at the central B plane, $z=z_{\mathrm{B}(1,2)}$. We choose phonon wave vectors of comparable magnitude ($|\mathbf q|\simeq0.05$~\AA$^{-1}$) along the two inequivalent high-symmetry directions $\Gamma\rightarrow M$ and $\Gamma\rightarrow K$. The corresponding displacement patterns [Fig.~\ref{fig:LO5_realspace}(a,h)] involve B-atom motion parallel to one B--B bond and inclined at $60^\circ$ to the other two for $\mathbf q\parallel\Gamma\rightarrow M$, whereas for $\mathbf q\parallel\Gamma\rightarrow K$ the motion is  perpendicular to one bond and inclined at $30^\circ$ to the other two. We examine the contributions beyond the screened dipolar approximation through $\Delta V_{\mathbf q\nu}^{\mathrm{res}}(\mathbf r)$ [Eq.~\eqref{eq:residual_potential}] and characterize the phase of its lattice-periodic part relative to the in-plane-uniform dipolar component $B_{0,\mathbf q\nu}(z)$ [Eq.~\eqref{eq:uniform_dipolar_component}] through $\Delta\phi_{\mathbf q\nu}(\mathbf r)\equiv\arg[\widetilde{\Delta V}_{\mathbf q\nu}^{\mathrm{res}}(\mathbf r)]-\arg[B_{0,\mathbf q\nu}(z)]$, modulo $2\pi$.

The atom-centered lobes of $|\Delta V_{\mathbf q\nu}^{2D,\mathrm{dip}}|$ decay toward the bond interiors. In contrast, after a steep decrease away from the near-atomic maxima, $|\Delta V_{\mathbf q\nu}|$ increases again within the bond-interstitial regions of the longitudinally distorted bonds, forming broad maxima [Fig.~\ref{fig:LO5_realspace}(b,c,e,i,j,l)]. For instance, along the bond parallel to the B-atom motion for $\mathbf q\parallel\Gamma\rightarrow M$, $|\Delta V_{\mathbf q\nu}|$ decreases from approximately $340$--$375$~meV near the atoms to $50$--$60$~meV at the adjacent minima before rising again to approximately $140$~meV within the bond interior. For $\mathbf q\parallel\Gamma\rightarrow M$, the regions over which $|\Delta V_{\mathbf q\nu}|$ exceeds 80\% of its maximum within the respective bond interior span approximately $0.65$ and $0.92$--$0.93$~\AA{} (35\% and 50\% of the bond length) for the bonds parallel and inclined at $60^\circ$ to the atomic motion, respectively. For $\mathbf q\parallel\Gamma\rightarrow K$, the corresponding regions span $0.70$--$0.81$~\AA{} (38--44\% of the bond length) for the two bonds inclined at $30^\circ$ to the atomic motion. Remarkably, $\arg[\Delta V_{\mathbf q\nu}]$ remains nearly constant over these regions [Fig.~\ref{fig:LO5_realspace}(f,m)].

The complex longitudinal bond-stretching amplitude is given by $s_{ij,\nu}\equiv\hat{\mathbf b}_{ij}\cdot\Delta\mathbf u_{ij,\nu}$, where $\hat{\mathbf b}_{ij}$ is the unit vector along the bond and $\Delta\mathbf u_{ij,\nu}$ is the difference between the displacements of the two atoms forming the bond, with their respective Bloch phase factors included. For $\mathbf q\parallel\Gamma\rightarrow M$, the bond-center value of $|\Delta V_{\mathbf q\nu}|$ is approximately $139$~meV for the bond aligned with the B-atom motion and $81$~meV for the other two. For $\mathbf q\parallel\Gamma\rightarrow K$, it is $69$--$71$~meV for the two bonds inclined at approximately $30^\circ$ to the atomic motion, nearly twice the value ($34$~meV) for the remaining bond. These trends indicate that the magnitude of $\Delta V_{\mathbf q\nu}$ within the B--B bond interiors depends sensitively on the extent to which the phonon stretches the individual bonds.

As illustrated for a single atomic displacement in Si by Brunin \textit{et al.}~\cite{Brunin2020_DynamicalQuadrupoles}, the induced charge density and the associated scattering potential exhibit similar spatial patterns in terms of the orientation and sign distribution of their lobes, despite differences in their detailed shapes and spatial extent. The extended bond-interstitial features of $\Delta V_{\mathbf q\nu}$ thus motivate experimental investigations of phonon-induced electronic charge redistribution within the covalent B network, particularly within the B--B bond interiors (see Sec.~SIX.B of the Supplemental Material).

The sensitivity to longitudinal bond stretching is particularly pronounced in $\Delta V_{\mathbf q\nu}^{\mathrm{res}}$ [Fig.~\ref{fig:LO5_realspace}(d,k)]. Along $\Gamma\rightarrow M$, its magnitude at the center of the bond aligned with the B-atom motion ($101$~meV) is nearly twice that at the centers of the other two bonds ($51$~meV). Along $\Gamma\rightarrow K$, the bond-center values of $|\Delta V_{\mathbf q\nu}^{\mathrm{res}}|$ for the two bonds inclined at approximately $30^\circ$ to the direction of the B-atom displacements ($\sim35$--$36$~meV) are nearly six times the corresponding value for the bond oriented perpendicular to the B-atom displacements ($\sim6$~meV) [Fig.~\ref{fig:LO5_realspace}(k)]. Thus, even among bonds with equivalent equilibrium electronic charge distributions, the magnitude of $\Delta V_{\mathbf q\nu}^{\mathrm{res}}$ within the bond interiors differs considerably depending on the extent of longitudinal bond stretching.

Over substantial portions of the interiors of bonds undergoing longitudinal stretching, $\widetilde{\Delta V}_{\mathbf q\nu}^{\mathrm{res}}$ is nearly in phase quadrature with $B_{0,\mathbf q\nu}(z)$. For $\mathbf q\parallel\Gamma\rightarrow M$, $\Delta\phi_{\mathbf q\nu}$ assumes nearly identical values in the two bonds inclined at $60^\circ$ to the atomic motion, differing by approximately $\pi$ from that in the parallel bond [Fig.~\ref{fig:LO5_realspace}(g)]. For $\mathbf q\parallel\Gamma\rightarrow K$, the values of $\Delta\phi_{\mathbf q\nu}$ in the two bonds inclined at $30^\circ$ to the atomic motion differ by approximately $\pi$ [Fig.~\ref{fig:LO5_realspace}(n)]. At the centers of the three bonds undergoing longitudinal stretching for $\mathbf q\parallel\Gamma\rightarrow M$ and the two for $\mathbf q\parallel\Gamma\rightarrow K$, the deviations from phase quadrature are approximately $8^\circ$--$11^\circ$. Since the phases of the $\mathbf G_\parallel=0$ components of $\widetilde{\Delta V}_{\mathbf q\nu}$ and $\widetilde{\Delta V}^{2D,\mathrm{dip}}_{\mathbf q\nu}$ differ by less than $0.3^\circ$ for both wave vectors, $\widetilde{\Delta V}_{\mathbf q\nu}^{\mathrm{res}}$ is also nearly in phase quadrature with the $\mathbf G_\parallel=0$ component of $\widetilde{\Delta V}_{\mathbf q\nu}$. 

These findings suggest that microscopic models of EPC in covalently bonded materials could benefit from incorporating the electronic response to individual bond distortions alongside the phonon-induced dipoles.

\begin{figure*}[htbp]
	\centering
	\includegraphics[width=\textwidth]{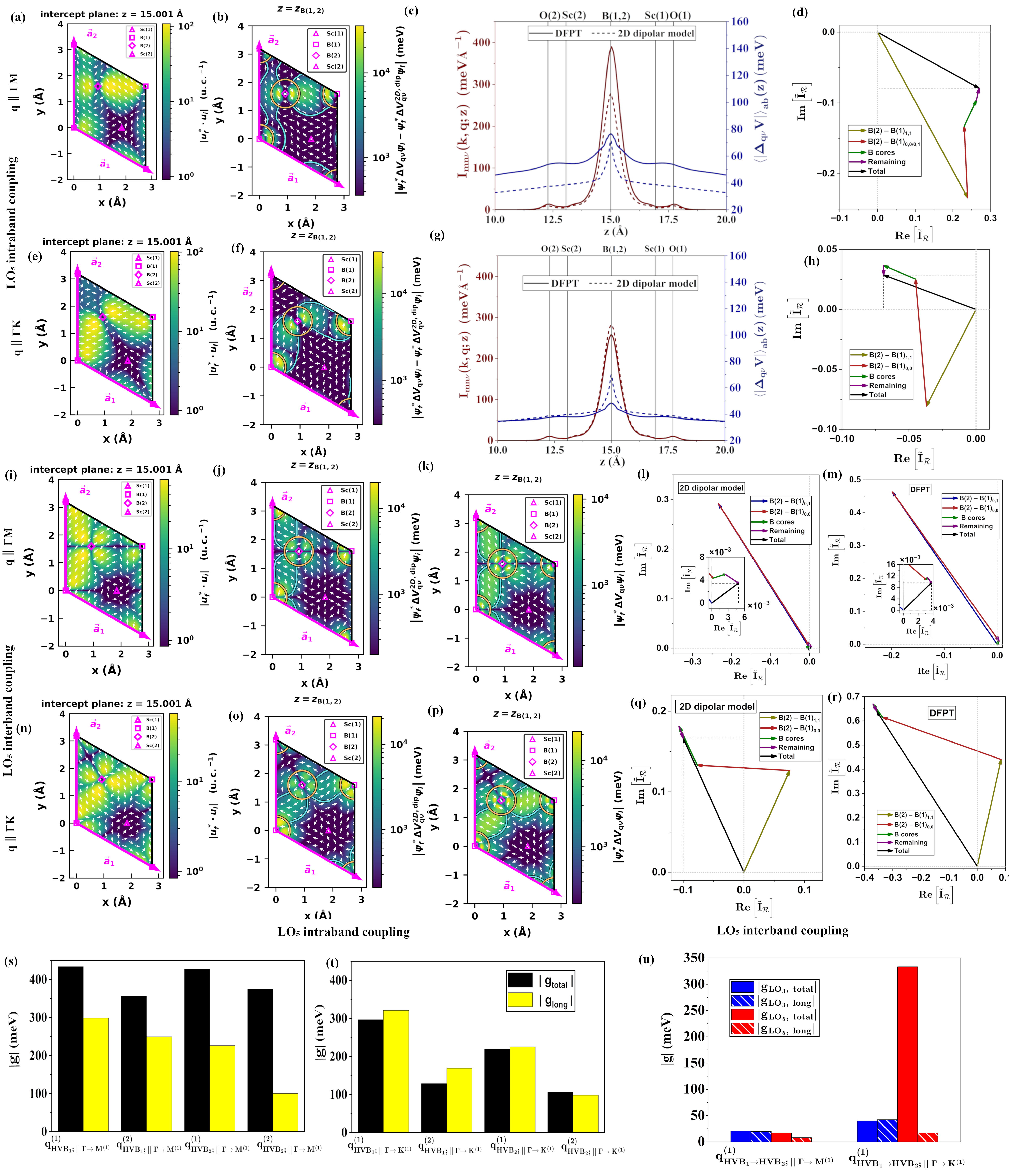}
	\caption{Spatially resolved LO$_5$ intraband (rows 1--2) and interband (rows 3--4) coupling for $\mathbf q\parallel\Gamma\rightarrow M$ (rows 1 and 3) and $\mathbf q\parallel\Gamma\rightarrow K$ (rows 2 and 4). (a,e,i,n) $|\psi^*_{m,\mathbf k+\mathbf q}\psi_{n,\mathbf k}|$. (b,f) $\rho_{mn\nu}^{\mathrm{res}}$ at the B plane; (c,g) corresponding planar-integrated profiles as a function of $z$; (d,h) phasor representations of the regional complex integrals. (j,o) $\rho_{mn\nu}$ and (k,p) $\rho_{mn\nu}^{2D,\mathrm{dip}}$ at the B plane. The corresponding regional phasors for the screened dipolar model and DFPT are shown in (l,q) and (m,r), respectively. The normalization and spatial partitioning used to evaluate the regional integrals are described in Sec.~SVI.F of the Supplemental Material. Insets show the smaller resultants on an enlarged scale. (s,t) LO$_5$ intraband $|g|$ for HVB$_1$ and HVB$_2$, respectively. (u) LO$_3$ (blue) and LO$_5$ (red) interband $|g|$ for HVB$_1\rightarrow$HVB$_2$. Solid and hatched bars denote $|g_{\mathrm{total}}|$ and $|g_{\mathrm{long}}|$, respectively, for both propagation directions.}
	\label{fig:EPI_2D_maps_LO5_GM_GK}
\end{figure*}

The extent to which these bond-interstitial contributions reinforce or cancel one another in the EPC matrix element depends on the spatial distribution and complex phase of the electronic transition density. Fig.~\ref{fig:EPI_2D_maps_LO5_GM_GK} examines $\rho_{mn\nu}(\mathbf k,\mathbf q;\mathbf r)$ and its regional complex integrals for representative intraband and interband transitions along $\Gamma\rightarrow M$ and $\Gamma\rightarrow K$.
For small $q$, the intraband transition density $S_{nn}\equiv\psi^*_{n,\mathbf k+\mathbf q}\psi_{n,\mathbf k}$ approaches $|\psi_{n,\mathbf k}|^2$ (up to an arbitrary global phase factor), and its phase is therefore nearly uniform within the unit cell wherever its magnitude is appreciable. For the representative intraband transition along $\Gamma\rightarrow M$, the initial and final electronic momenta are related by $\mathbf k_f=-\mathcal M_M\mathbf k_i$, where $\mathcal M_M$ denotes reflection in the vertical mirror plane intersecting the B plane along the line joining B(2) and B(1)$_{1,1}$ [Fig.~\ref{fig:LO5_realspace}(a)]. The combination of mirror and time-reversal symmetries then ensures that $S_{nn}$ is even under $\mathcal M_M$, even though the individual electronic states need not be mirror eigenstates (Sec.~SVI.E, Supplemental Material).

For the representative intraband transition along $\Gamma\rightarrow K$, the nearly uniform phase of $S_{nn}$ and the phase difference of approximately $\pi$ between $\widetilde{\Delta V}_{\mathbf q\nu}^{\mathrm{res}}$ in the two longitudinally distorted bond interiors result in pronounced destructive interference between the corresponding EPC contributions [Fig.~\ref{fig:EPI_2D_maps_LO5_GM_GK}(f,h)]. Along $\Gamma\rightarrow M$, however, the contributions from the two inclined bonds reinforce one another, resulting in considerably less cancellation among the bond contributions [Fig.~\ref{fig:EPI_2D_maps_LO5_GM_GK}(b,d)].

For the representative $\mathrm{HVB}_1\rightarrow\mathrm{HVB}_2$ interband transition $\Gamma\rightarrow M^{(1)}$ [$|\mathbf q|\sim0.013\,(2\pi/a)$, Fig.~S8(b) of the Supplemental Material], both the initial and final electronic momenta are invariant under reflection in the vertical mirror plane $\mathcal M_M$ containing the $\Gamma\rightarrow M$ direction. The opposite mirror parities of the two electronic states are reflected in $S_{21}(\mathcal M_M\mathbf r)\simeq-S_{21}(\mathbf r)$, whereas $\Delta V_{\mathbf q\nu}$ is predominantly even under $\mathcal M_M$ (Sec.~SVI.E, Supplemental Material). The resulting predominantly mirror-odd character of both $\rho_{21\nu}$ and $\rho_{21\nu}^{2D,\mathrm{dip}}$ leads to essentially complete cancellation of the EPC contributions upon integration over the B plane. To quantify this cancellation, we define $C_B\equiv|\int_A\rho_{21\nu}\,d^2\mathbf r_\parallel|/\int_A|\rho_{21\nu}|\,d^2\mathbf r_\parallel$, which is only $0.37\%$ for $\rho_{21\nu}$ and $0.17\%$ for $\rho_{21\nu}^{2D,\mathrm{dip}}$.

For the representative interband transition $\Gamma\rightarrow K^{(1)}$ [$|\mathbf q|\sim0.013\,(2\pi/a)$, Fig.~S8(b) of the Supplemental Material], the initial and final electronic momenta are approximately invariant under the combination of time reversal and reflection in the vertical mirror plane $\mathcal M_K$, which intersects the B plane along the line joining B(2) and B(1)$_{0,1}$ [Fig.~\ref{fig:LO5_realspace}(h)]. Consequently, $S_{21}(\mathcal M_K\mathbf r)\simeq e^{i\varphi}S_{21}^*(\mathbf r)$ (Sec.~SVI.E, Supplemental Material). Unlike the mirror-odd relation along $\Gamma\rightarrow M$, this relation connects the complex phases of the transition density at mirror-related positions through complex conjugation rather than a fixed phase difference of $\pi$. The considerably weaker cancellation of the EPC contributions along $\Gamma\rightarrow K$ is reflected in the values of $C_B$, which increase to $36.2\%$ and $15.4\%$ for $\rho_{21\nu}$ and $\rho_{21\nu}^{2D,\mathrm{dip}}$, respectively.

As for the intraband transitions discussed above, $\Delta V_{\mathbf q\nu}$ exhibits extended regions of enhanced magnitude within the longitudinally distorted B--B bonds. For the interband transition along $\Gamma\rightarrow K$, the mean $|\Delta V_{\mathbf q\nu}|$ within each of the two dominant bond-interstitial regions is approximately $2.6$ times that of $|\Delta V_{\mathbf q\nu}^{2D,\mathrm{dip}}|$. In addition to this enhancement, differences in the spatial phase distributions of the two potentials appreciably alter the interference between the bond contributions, as evident from the phasor representations of the regional integrals of the EPC densities in Fig.~\ref{fig:EPI_2D_maps_LO5_GM_GK}(l,m,q,r). For $\mathbf q\parallel\Gamma\rightarrow M$, the two dominant bond phasors are nearly antiparallel, with phase differences of $179.6^\circ$ and $179.2^\circ$ for $\rho_{21\nu}^{2D,\mathrm{dip}}$ and $\rho_{21\nu}$, respectively. Along $\Gamma\rightarrow K$, the phase difference between the two bond contributions is $118.4^\circ$ in the screened dipolar model but $78.3^\circ$ in DFPT, resulting in destructive interference in the former and constructive interference in the latter. The dipolar EPC densities at mirror-related positions along the two B--B bonds, approximately $0.15$--$0.20$~\AA{} from their midpoints toward B(2), are nearly antiparallel [Fig.~\ref{fig:EPI_2D_maps_LO5_GM_GK}(p)]. However, the integrated bond contributions reflect the spatial variation of the complex EPC densities over the respective bond regions. For $\rho_{21\nu}^{\mathrm{res}}$, the phase difference between the EPC densities at mirror-related positions near the bond midpoints is approximately $60^\circ$ along $\Gamma\rightarrow K$.

Along $\Gamma\rightarrow K$, owing to the enhanced magnitude and comparatively uniform phase of $\rho_{21\nu}$ within the two longitudinally distorted bond interiors and the constructive interference between their contributions, the magnitude of the sum of the two regional integrals amounts to $95.6\%$ of $|I_{21\nu}(\mathbf k,\mathbf q;z_{\mathrm{B}(1,2)})|$.

For this interband transition, the $\mathbf G_\parallel=0$ component of $\widetilde{\Delta V}_{\mathbf q\nu}$ yields a B-plane integral whose magnitude is only $2.5\%$ of $|I_{21\nu}(\mathbf k,\mathbf q;z_{\mathrm{B}(1,2)})|$, whereas the $\mathbf G_\parallel\ne0$ components alone yield $\sim99.5\%$ of this magnitude. 

For the representative LO$_5$ interband transition along $\Gamma\rightarrow K$, the EPW values of $|g_{\mathrm{total}}|$ and $|g_{\mathrm{long}}|$ are $333.10$ and $16.71$~meV, respectively. Even upon retaining the $\mathbf G_\parallel\ne0$ components of $\widetilde{\Delta V}_{\mathbf q\nu}^{2D,\mathrm{dip}}$, integration using the screened dipolar potential, normalized to the corresponding intraband matrix element (Sec.~\ref{sec:computational_details}), yields an EPC magnitude of only $64.03$~meV. Thus, the particularly strong interband coupling cannot be accounted for merely by retaining the microscopic Fourier components of the screened dipolar potential.

As shown in Fig.~\ref{fig:EPI_2D_maps_LO5_GM_GK}(u), the LO$_3$ interband coupling between the two $\Gamma$-centered valence-band pockets is weak compared with the corresponding intraband coupling in both directions, with $|g_{\mathrm{total}}|$ and $|g_{\mathrm{long}}|$ remaining comparable, consistent with its predominantly dipolar character. The LO$_5$ interband coupling, however, exhibits a pronounced directional dependence, with $|g_{\mathrm{total}}|$ for the representative small-$q$ transition along $\Gamma\rightarrow K$ being nearly 20 times that along $\Gamma\rightarrow M$ (Table~S3, Supplemental Material). Notably, for the same propagation direction ($\Gamma\rightarrow K$), the contributions arising from $\Delta V_{\mathbf q\nu}^{\mathrm{res}}$ within the longitudinally distorted bonds interfere destructively for the representative intraband transition but constructively for the interband transition.

While the LO$_5$ intraband EPC magnitudes substantially exceed the interband EPC magnitude along $\Gamma\rightarrow M$, the interband EPC magnitude along $\Gamma\rightarrow K$ exceeds those of the representative intraband transitions within either valence band (Tables~S2 and S3, Supplemental Material). Given that both valence-band pockets derive predominantly from the in-plane orbitals of the hexagonal B sheet, structurally analogous to that in MgB$_2$, these findings may motivate studies of phonon-mediated interband carrier redistribution following photoexcitation, as observed experimentally in MgB$_2$~\cite{Baldini2017_Interband}.

\subsubsubsection{Intravalley coupling between LCB edge states and LA phonons: Anisotropic piezoelectric response and contributions beyond the screened dipolar model}

We now examine the coupling of acoustic phonons to LCB edge states. In contrast to that of the HVB edge states, the planar-averaged probability density of the LCB state at $K$ exhibits a node at the central B plane and pronounced minima at the Sc and O planes (Fig.~S14, Supplemental Material). The density peaks approximately $0.65$~\AA\ on either side of the B plane and $0.32$~\AA\ on either side of each O plane.

Long-wavelength acoustic EPC involves deformation-potential (DP) and piezoelectric (PE) interactions, arising respectively from local variations of the crystal potential induced by lattice deformation and macroscopic electric fields generated by strain-induced polarization \cite{Kaasbjerg2013_Acoustic,Martin1972_Piezoelectricity,Ponce2023_2D}. The strain-induced polarization includes contributions from both the clamped-ion electronic response and internal strain, with the contribution of rigid translation to the ionic dipolar source vanishing owing to the acoustic sum rule for $\mathbf Z_\kappa^*$. The horizontal mirror symmetry $\sigma_h$ forbids coupling to ZA phonons between electronic states of the same mirror parity \cite{Alidoosti2022_Sigmah}. For the in-plane acoustic branches, the long-wavelength LA DP and PE matrix elements in monolayer MoS$_2$ have been shown to be approximately in quadrature, whereas the corresponding TA contributions interfere \cite{Kaasbjerg2013_Acoustic}. Here, we compare $|g_{\mathrm{total}}|$ and $|g_{\mathrm{long}}|$ for different acoustic branches along the two inequivalent high-symmetry directions.

The very weak ZA coupling in Fig.~\ref{fig:smallq_EPC_comparison}(b) is consistent with the selection rule imposed by $\sigma_h$. The screened dipolar contribution is strongest for LA along $\Gamma\rightarrow M$ and TA along $\Gamma\rightarrow K$, with the complementary channels strongly suppressed. The total TA coupling remains weak along $\Gamma\rightarrow M$, whereas along $\Gamma\rightarrow K$ it is appreciable near $\Gamma$ but falls below $|g_{\mathrm{long}}|$ over much of the plotted interval, indicating destructive interference with the remaining EPC contribution.

The directional dependence of $|g_{\mathrm{long}}|$ follows the symmetry-imposed anisotropy of the piezoelectric response in crystals with $D_{3h}$ symmetry. Taking $\theta_{\Gamma M}$ as the reference direction, the longitudinal component of the strain-induced polarization, $\hat{\mathbf q}\cdot\mathbf P_{\mathbf q\nu}$, varies as $\cos[3(\theta-\theta_{\Gamma M})]$ and $-\sin[3(\theta-\theta_{\Gamma M})]$ for LA and TA phonons, respectively \cite{Kaasbjerg2013_Acoustic,SaiMele2003_Piezo}. The leading PE contribution thus vanishes for LA along $\Gamma\rightarrow K$ and TA along $\Gamma\rightarrow M$. 

For the representative intravalley LA transitions along $\Gamma\rightarrow M$ and $\Gamma\rightarrow K$, $|g_{\mathrm{total}}|$ is 50.15 and 45.73~meV, respectively, whereas $|g_{\mathrm{long}}|$ is 27.02 and 1.80~meV (Table~S4, Supplemental Material). Thus, despite an approximately fifteenfold difference in $|g_{\mathrm{long}}|$, the total LA coupling strengths are comparable along the two directions. For the $\Gamma\rightarrow K$ transition, $|g_{\mathrm{total}}-g_{\mathrm{long}}|\geq43.93$~meV, establishing that the LA coupling along this direction is predominantly sustained by interactions beyond the screened dipolar approximation. 

The substantial LA coupling to LCB states along both directions is particularly relevant to lattice thermal transport. As discussed in Sec.~\ref{subsec:thermal_conductivity}, enhanced phonon--electron scattering of heat-carrying LA phonons near $\Gamma$ accounts for most of the reduction in $\kappa_L$ under electron doping.

\subsubsection{Intervalley LA coupling between the $K$ and $K'$ valleys}
\label{subsubsec:intervalley_EPI}
Having examined the importance of contributions beyond the screened dipolar model at small $\mathbf q$, we now consider intervalley transitions involving phonons with wavevectors at or near the Brillouin-zone corners. We compare the coupling of LCB states to LA, LO$_1$, ZO$_1$, TO$_3$, and TO$_5$ phonons in terms of the symmetry properties and microscopic spatial characteristics of $\Delta V_{\mathbf q\nu}$ and $S_{mn}$ (the representative intervalley scattering vectors are shown in Fig.~S8(c) of the Supplemental Material).

For the $K'\rightarrow K$ transition between the LCB extrema, $\mathbf q=\mathbf K$ modulo a reciprocal-lattice vector. The little group at both valleys is $C_{3h}$. The LCB states at $K'$ and $K$ transform according to the one-dimensional irreducible representations $E''$ and $E''^*$, with $C_3$ eigenvalues $\omega$ and $\omega^2$, respectively ($\omega=\exp(2\pi i/3)$). Both states are odd under $\sigma_h$. Based on the symmetry properties of $\mathbf u_{\kappa\nu}(\mathbf K)$ (Sec.~SVI.G, Supplemental Material), LA and TO$_3$ belong to $E'$, with $C_3$ eigenvalue $\omega$, whereas ZO$_1$ and TO$_5$ belong to $A'$. LO$_1$ is odd under $\sigma_h$, which also precludes its coupling between states on the electron pockets around $K$ and $K'$.

A necessary condition for a nonvanishing EPC matrix element is that the direct product $\Gamma_f^*\otimes\Gamma_{\Delta V_\nu}\otimes\Gamma_i$ contain the totally symmetric representation $A'$. For the $K'\rightarrow K$ LCB transition, $S_{fi}$ is even under $\sigma_h$ and has $C_3$ eigenvalue $\omega^2$. Consequently, only perturbing potentials that are even under $\sigma_h$ and have $C_3$ eigenvalue $\omega$ can contribute to the EPC. Coupling to LA and TO$_3$ is therefore symmetry-allowed, whereas coupling to ZO$_1$ and TO$_5$ is forbidden by $C_3$ symmetry and that to LO$_1$ by $\sigma_h$.

Owing to the finite extent of the electron pockets centered at $K$ and $K'$, the common little group of $\mathbf k_i$, $\mathbf k_f$, and $\mathbf q$ for intervalley scattering is generally reduced to $C_s$, with $\sigma_h$ as its only nontrivial symmetry operation. The LA, ZO$_1$, TO$_3$, and TO$_5$ modes are even under $\sigma_h$, and coupling to all four is symmetry-allowed. Nevertheless, the vanishing of the ZO$_1$ and TO$_5$ matrix elements at the valley extrema constrains their behavior in the vicinity of $K$ and $K'$. Writing $\mathbf k_i=\mathbf K'+\delta\mathbf k_i$ and $\mathbf k_f=\mathbf K+\delta\mathbf k_f$, a Taylor expansion of the matrix elements in a smooth local gauge yields
\begin{equation}
	g_\nu =
	\mathbf{A}_\nu\cdot\delta\mathbf{k}_i+
	\mathbf{B}_\nu\cdot\delta\mathbf{k}_f+
	O(\delta k^2),
	\qquad
	\nu=\mathrm{ZO}_1,\mathrm{TO}_5.
\end{equation}

Both LA and TO$_3$ admit a nonzero zeroth-order term by symmetry and exhibit qualitatively similar displacement patterns in the Sc and O sublattices. The disparity in their coupling strengths far exceeds that attributable to the frequency dependence of the phonon displacement amplitudes. Its microscopic origin is examined below in terms of the spatial distributions and relative phases of $\Delta V_{\mathbf q\nu}$ and $S_{mn}$.

Intervalley acoustic EPC in monolayer MoS$_2$ has been investigated through double-resonance Raman spectroscopy~\cite{Carvalho2017_Intervalley} and implicated in Holstein-polaron formation~\cite{Kang2018_NatMat}. For MoS$_2$, Kaasbjerg \textit{et al.} identified first-order deformation potentials for the intervalley LA and TA phonons and a zeroth-order deformation potential for the intervalley LO phonon~\cite{Kaasbjerg2012}. While both monolayers have $D_{3h}$ point-group symmetry, the LA phonons at $K$ transform according to different irreducible representations, $A'$ in MoS$_2$ and $E'$ in $h$-Sc$_2$B$_2$O$_2$. The rotational symmetry of the LA perturbation precludes coupling between the conduction-band valley extrema in MoS$_2$, whereas it permits a nonzero zeroth-order term in the intervalley EPC matrix element in $h$-Sc$_2$B$_2$O$_2$.

\begin{figure*}[htbp]
	\centering
	\includegraphics[width=0.9\textwidth]{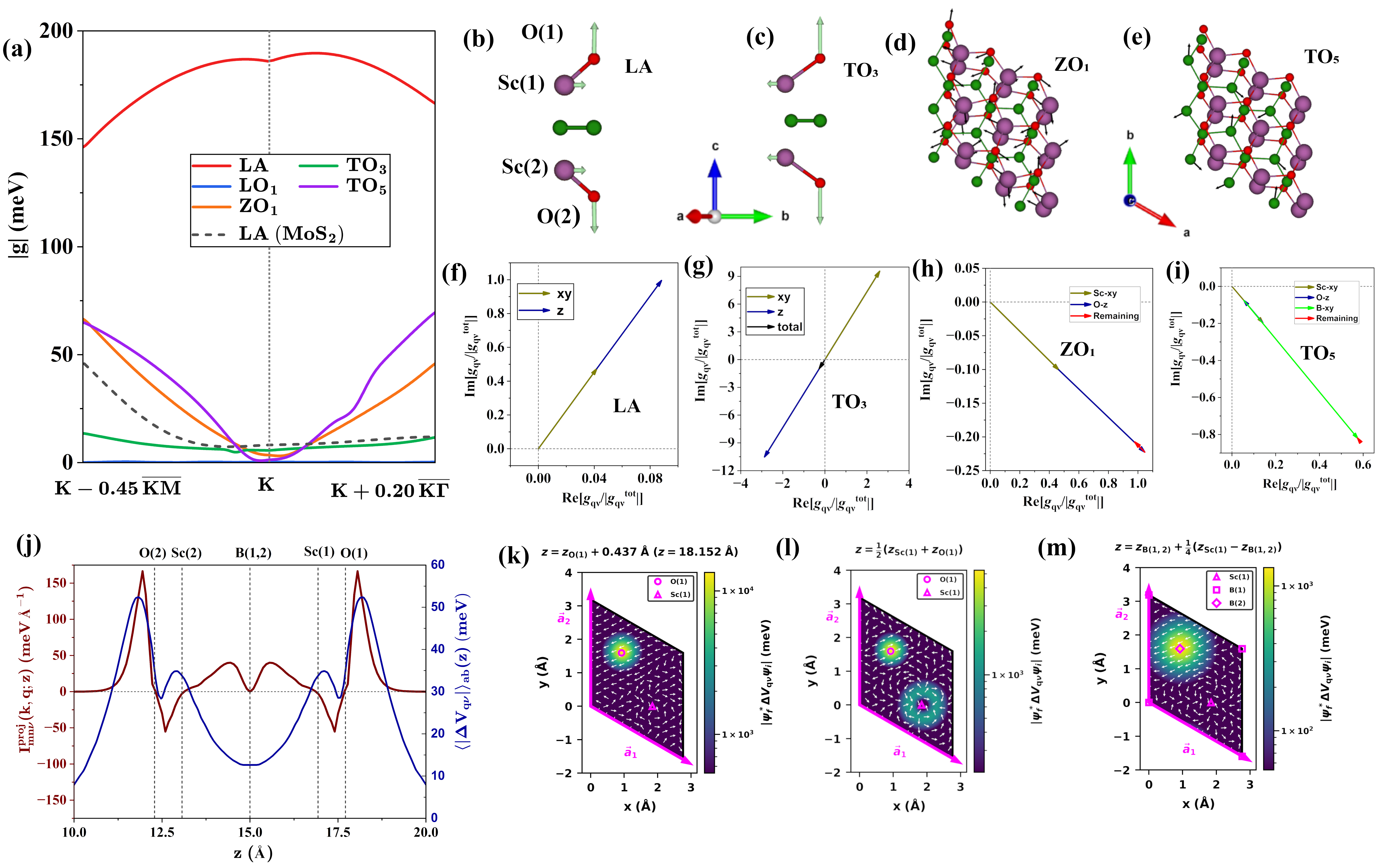}
	\caption{Intervalley EPC in the LCB of monolayer $h$-Sc$_2$B$_2$O$_2$. (a) $|g|$ along the intervalley scattering path through $K$, with LA coupling in monolayer MoS$_2$ shown for comparison. (b--e) $\mathbf u_{\kappa\nu}(\mathbf K)$ for LA, TO$_3$, ZO$_1$, and TO$_5$, respectively. (f,g) EPC contributions from in-plane ($xy$) and out-of-plane ($z$) atomic displacements for LA and TO$_3$, respectively. (h,i) EPC contributions from selected atomic displacement components for ZO$_1$ and TO$_5$, respectively. All phasors are normalized by $|g_{\mathbf q\nu}^{\mathrm{tot}}|$. (j) $I^{\mathrm{proj}}_{mn\nu}(\mathbf k,\mathbf q;z)$ (dark red) and $\langle|\Delta V_{\mathbf q\nu}|\rangle_A(z)$ (blue) for LA, with vertical dashed lines indicating the atomic planes. (k--m) Complex EPC density for LA at selected $z$ coordinates, with colour and arrows representing magnitude and phase, respectively. Panels (f,g,j--m) correspond to the $K'\rightarrow K$ transition between the valley extrema, whereas (h,i) correspond to the representative near-$K$ transition.}
	\label{fig:intervalley_LA_TO3}
\end{figure*}

As shown in Fig.~\ref{fig:intervalley_LA_TO3}(a), the intervalley LA coupling in $h$-Sc$_2$B$_2$O$_2$ exceeds 140~meV throughout the momentum range examined, reaching nearly 190~meV. In contrast, consistent with the absence of a zeroth-order intervalley LA deformation potential in MoS$_2$~\cite{Kaasbjerg2012}, our calculations yield a pronounced minimum in $|g|$ at $K$, with the coupling increasing away from the zone corner. For the $K'\rightarrow K$ transition between the valley extrema, the DFPT values of $|g_{\mathrm{LA}}|$ and $|g_{\mathrm{TO}_3}|$ are 184.21 and 6.20~meV, respectively, differing by a factor of nearly 30 despite both phonons belonging to $E'$ at $K$. For the representative near-$K$ transition, the corresponding EPW values are 162.74 and 13.54~meV, differing by a factor of approximately 12 [Fig.~\ref{fig:intervalley_LA_TO3}(a)].

The phonon displacement patterns $\mathbf u_{\kappa\nu}(\mathbf K)$ [Fig.~\ref{fig:intervalley_LA_TO3}(b,c)] exhibit similar circular in-plane motion of the Sc atoms and out-of-plane motion of the O atoms for LA and TO$_3$, with differences in the relative amplitudes and phases of the displacement components. Notably, the strong intervalley LA coupling occurs with the B atoms remaining nearly stationary. For both modes, $\sigma_h$ relates the EPC contributions arising from corresponding displacement components of mirror-related atoms, but does not constrain the relative phase between the net in-plane and out-of-plane contributions.

The displacement-resolved EPC matrix elements obtained using the EPA implementation in Quantum ESPRESSO [Fig.~\ref{fig:intervalley_LA_TO3}(f,g)] reveal constructive interference between the contributions from in-plane and out-of-plane atomic displacements for LA, but near-complete cancellation for TO$_3$. The projections of these contributions onto the phase of the respective total EPC matrix elements are $+87.56$ and $+96.65$~meV for LA and $-61.39$ and $+67.59$~meV for TO$_3$, respectively.

To examine how different spatial regions contribute to the LA coupling, we project the complex $I_{mn\nu}(\mathbf k,\mathbf q;z)$ onto the phase of the corresponding $g_{mn\nu}(\mathbf k,\mathbf q)$ evaluated using $\Delta V_{\mathbf q\nu}$:
\begin{equation}
	I^{\mathrm{proj}}_{mn\nu}(\mathbf k,\mathbf q;z)=
	\operatorname{Re}\!\left[
	I_{mn\nu}(\mathbf{k},\mathbf{q};z)
	\frac{g_{mn\nu}^*(\mathbf{k},\mathbf{q})}
	{|g_{mn\nu}(\mathbf{k},\mathbf{q})|}
	\right],
\end{equation}
so that $\int dz\,I^{\mathrm{proj}}_{mn\nu}(\mathbf k,\mathbf q;z)=|g_{mn\nu}|$.

For LA, both $\langle|\Delta V_{\mathbf q\nu}|\rangle_A(z)$ and $I^{\mathrm{proj}}_{mn\nu}(\mathbf k,\mathbf q;z)$ exhibit pronounced maxima outside the O planes [Fig.~\ref{fig:intervalley_LA_TO3}(j)]. The EPC contributions from these regions reinforce those between the Sc and B planes, whereas the contributions from the regions between the Sc and O planes partially compensate them. This interference is also reflected in the spatial phase variations of $\rho_{mn\nu}$ in Fig.~\ref{fig:intervalley_LA_TO3}(k--m). 

For LO$_1$, the opposite mirror parities of $\Delta V_{\mathbf q\nu}$ and $S_{mn}$ render $\rho_{mn\nu}$ odd under $\sigma_h$, resulting in cancellation of the EPC contributions from the two halves of the monolayer. 

Despite the vanishing of their matrix elements at the valley extrema by $C_3$ symmetry, ZO$_1$ and TO$_5$ exhibit appreciable intervalley coupling for the representative near-$K$ transition, with EPW values of $|g_{\mathrm{ZO}_1}|=51.20$~meV and $|g_{\mathrm{TO}_5}|=72.74$~meV. The displacement-resolved phasors in Fig.~\ref{fig:intervalley_LA_TO3}(h,i) reveal constructive interference between the contributions from in-plane Sc and out-of-plane O displacements for ZO$_1$, whereas the TO$_5$ coupling is dominated by in-plane B displacements. For TO$_5$, the contribution from the out-of-plane O displacements partially compensates that from the in-plane displacements. Additional spatial analysis is presented in Sec.~SVI.G of the Supplemental Material.

\subsection{Carrier Mobility and Relaxation Time}

\label{subsection:Carrier_Mobility_Relaxation_Tme}

We relate microscopic EPC to $\mu$ through the state-resolved scattering rates $\tau_{n\mathbf{k}}^{-1}$ obtained from the on-shell, temperature-dependent Fan--Migdal self-energy~\cite{Migdal1958, Ponce2018}. The semiclassical transport calculation uses $1/\tau_{n\mathbf{k}}=(2/\hbar)\operatorname{Im}\Sigma_{n\mathbf{k}}(\varepsilon_{n\mathbf{k}},T)$~\cite{Giustino2017_EPI, nery2018quasiparticles}. Carrier lifetimes generally decrease away from the band edges and with increasing temperature (Fig.~S6, Supplemental Material).

\begin{figure*}[htbp]
	\centering
	\includegraphics[width=0.85\textwidth]{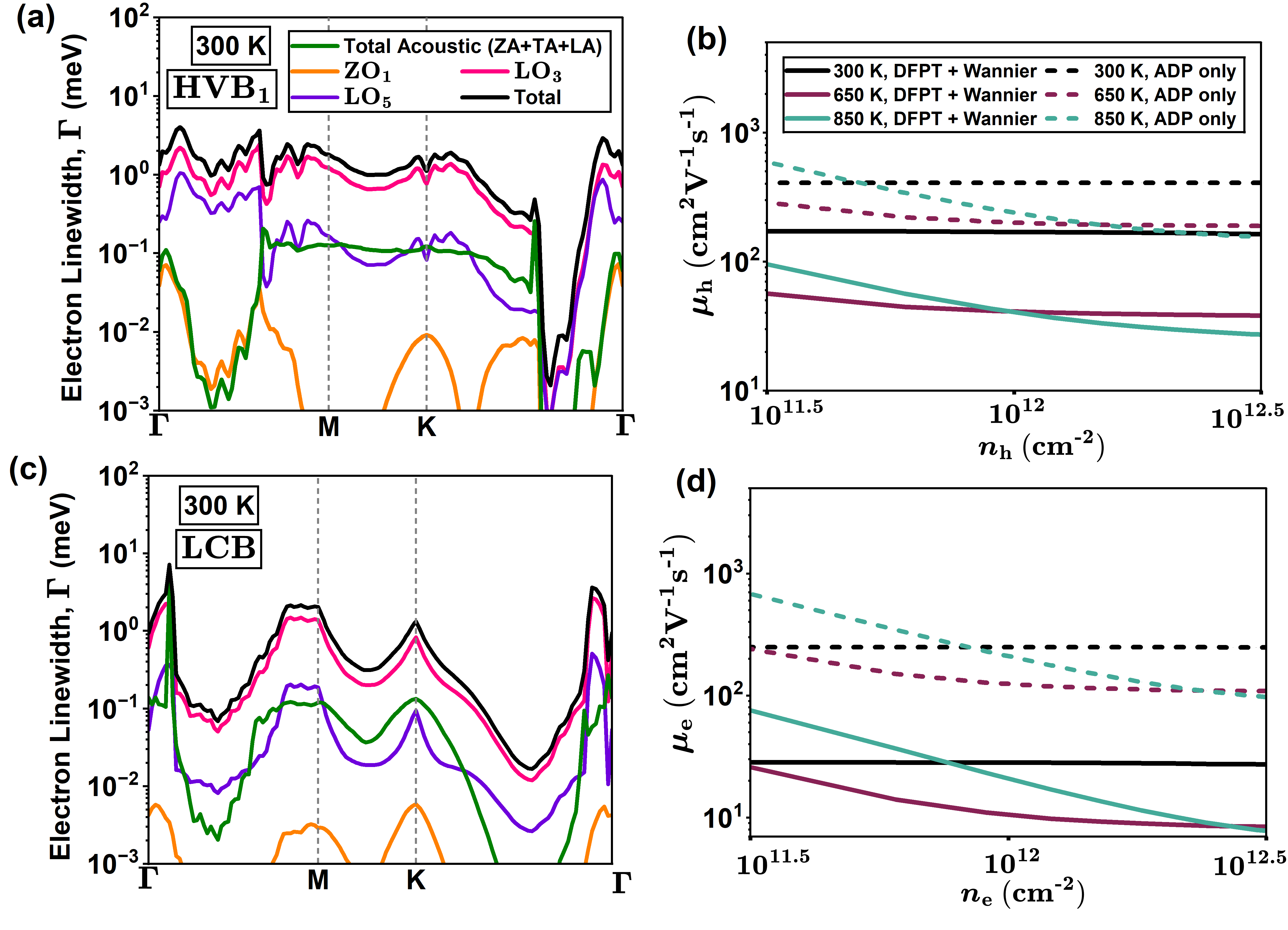}
	\caption{Phonon-branch-resolved electronic linewidths and carrier mobilities in monolayer $h$-Sc$_2$B$_2$O$_2$. (a,c) Electronic linewidths at 300~K along the high-symmetry path for (a) HVB$_1$ and (c) LCB, showing the contributions from individual phonon branches. (b,d) Hole and electron mobilities, respectively, as functions of two-dimensional carrier concentration at 300, 650, and 850~K. Solid curves denote the DFPT--Wannier calculations, while dashed curves represent the acoustic deformation-potential approximation.}
	\label{fig:electronic_linewidth_mobility}
\end{figure*}

At 300~K, LO$_3$ contributes $53\%$ and $56\%$ of the HVB$_1$ and HVB$_2$ linewidths, respectively, while LO$_5$ contributes $14$--$19\%$ [Fig.~\ref{fig:electronic_linewidth_mobility}(a) for HVB$_1$]. This is consistent with the strong intersublattice coupling of LO$_3$ and the B--B bond-interstitial response of LO$_5$ discussed in Sec.~\ref{subsubsec:interfacial_EPI} and Sec.~\ref{subsubsec:smallq_EPI}. The combined ZA, TA, and LA contribution, as well as the separate ZO$_1$ contribution, is below $5\%$.

At the LCB valley [Fig.~\ref{fig:electronic_linewidth_mobility}(c)], LO$_3$ contributes $62\%$, LO$_5$ approximately $7\%$, and acoustic modes approximately $10\%$. The strong intervalley LA coupling (Sec.~\ref{subsubsec:intervalley_EPI}) may account for part of the latter, which is not captured by conventional long-wavelength acoustic deformation-potential (ADP) theory. Related investigations of phonon-limited carrier mobility have been reported for 3C-SiC, SnP$_2$Se$_6$, SnSe monolayers, and pentagonal bismuth-based monolayers~\cite{Meng2019_SiC,Zhang2026_SnP2Se6,Ma2018_SnSe,Vatsa2026}.

In the nondegenerate regime up to $10^{12.5}$~cm$^{-2}$ [Fig.~\ref{fig:electronic_linewidth_mobility}(b,d)], the Boltzmann transport equation (BTE) yields hole and electron mobilities of approximately $172$ and $28.5$~cm$^{2}$\,V$^{-1}$\,s$^{-1}$ at $10^{11}$~cm$^{-2}$ and 300~K. The conventional ADP approximation~\cite{Bardeen1950} substantially overestimates the mobilities. At the low-doping limit, its 300~K values are approximately $409$ and $249$~cm$^{2}$\,V$^{-1}$\,s$^{-1}$ for holes and electrons, respectively.

Fitting $\mu\propto T^{-\gamma}$ at $10^{12.5}$~cm$^{-2}$ (Fig.~S7, Supplemental Material) gives ADP exponents of $0.99$ (holes) and $1.04$ (electrons), consistent with the approximately inverse-temperature dependence expected for equipartition acoustic scattering~\cite{Hwang2008_2D}. The corresponding \textit{ab initio} exponents, $1.92$ and $1.54$, indicate a much stronger temperature dependence. Together with the dominant LO$_3$ and LO$_5$ linewidth contributions for holes and LO$_3$ contribution for electrons, this is consistent with substantial polar optical-phonon scattering~\cite{Verdi2015_Polar, Ponce2023_2D}, explaining the limitations of an ADP-only treatment.

\subsection{Effects of Electron--Phonon Interaction on Phonon Damping and Lattice Thermal Transport}
\label{subsec:thermal_conductivity}
In undoped $h$-Sc$_{2}$B$_{2}$O$_{2}$, phonon--electron (ph-el) scattering is negligible over the temperature range considered. Driving $E_F$ into the band edges, feasible in 2D materials by ionic-liquid gating or intercalation~\cite{Costanzo2018_MoS2, Wu2023_Gating}, activates this channel alongside intrinsic anharmonic phonon--phonon (ph-ph) scattering~\cite{Liao2015_Combined, Wang2017_SiC}.

\begin{figure}[htbp]
	\centering
	\includegraphics[width=0.9\linewidth]{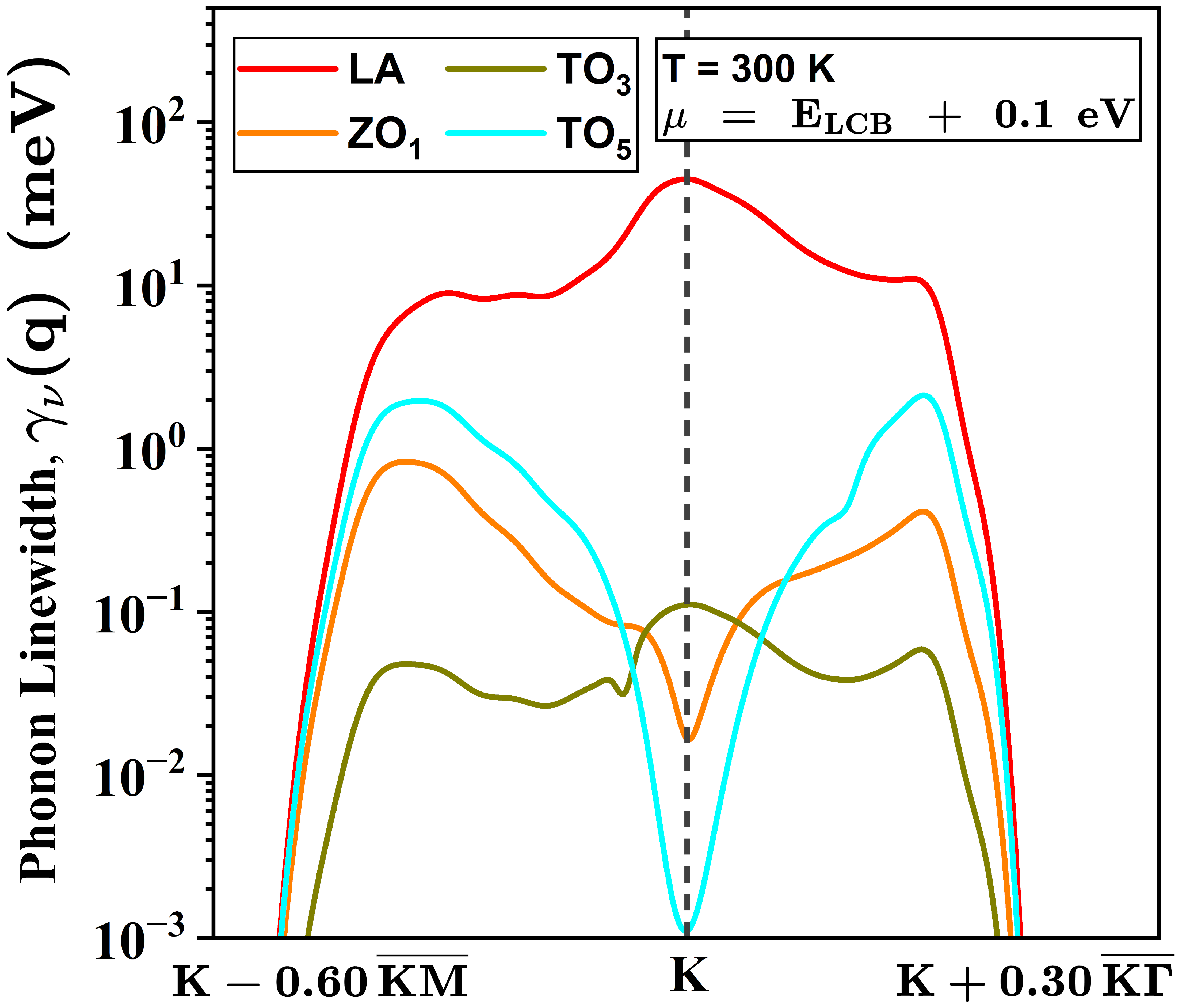}
	\caption{Momentum-resolved on-shell phonon--electron linewidth parameter $\hbar\gamma_{\nu}(\mathbf q)$ (meV) for the LA, ZO$_1$, TO$_3$, and TO$_5$ branches near $\mathbf K$ along the $M$--$K$--$\Gamma$ path at 300~K. Electron doping corresponds to $\mu_{\mathrm{chem}}=E_{\mathrm{LCB}}+0.1$~eV ($n_e=8.6\times10^{13}$~cm$^{-2}$). The vertical dashed line marks $\mathbf q=\mathbf K$.}
	\label{fig:linewidths}
\end{figure}

\begin{figure}[htbp]
	\centering \includegraphics[width=0.85\linewidth]{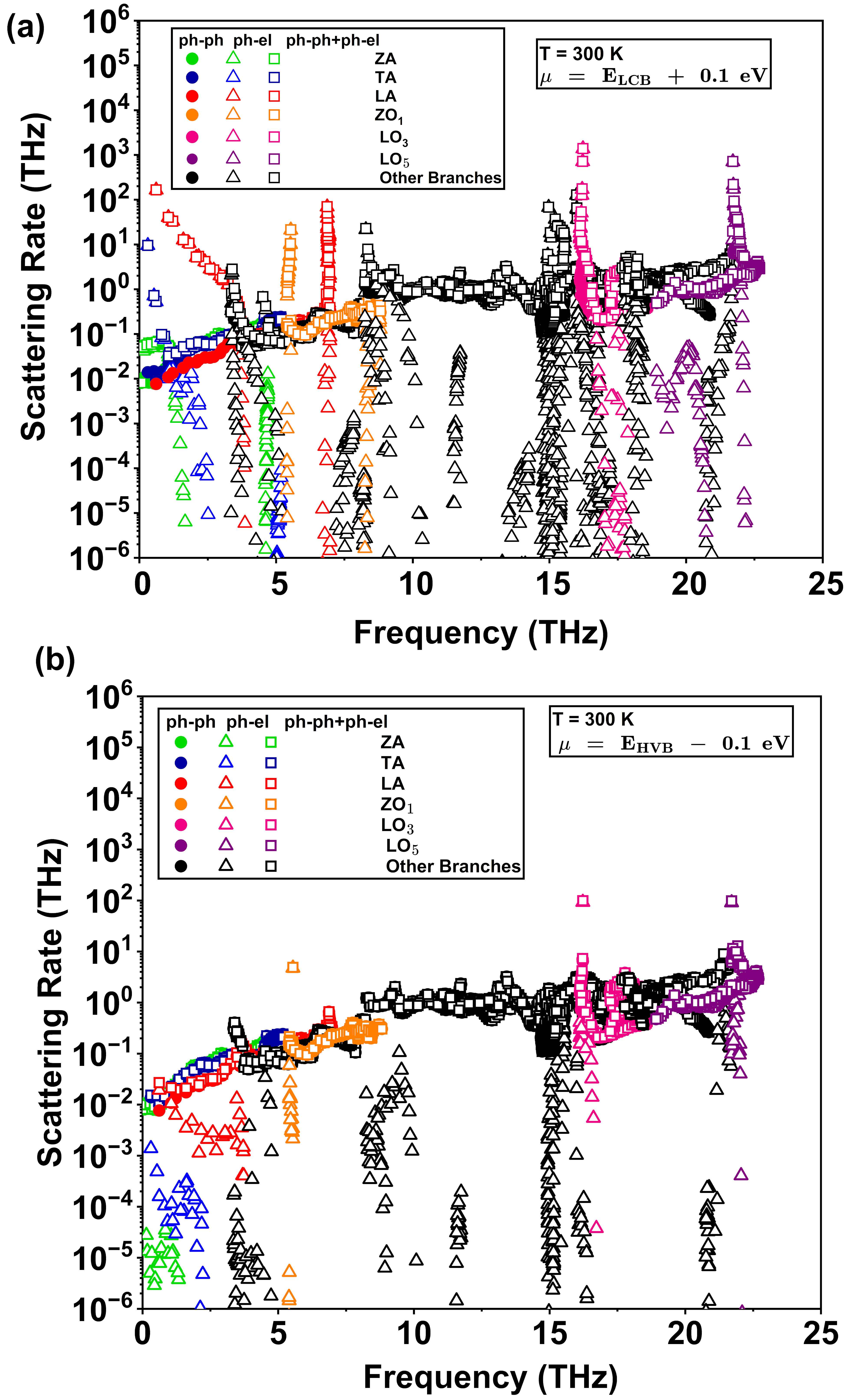}
	\caption{$\tau_{\text{ph-el},\,\nu\mathbf{q}}^{-1}$, 
		($\tau_{\text{ph-ph},\,\nu\mathbf{q}}^{-1}$), 
		and ($\tau_{\text{ph-ph+ph-el},\,\nu\mathbf{q}}^{-1}$) 
		for (a) $n_e = 8.6 \times 10^{13}\,\text{cm}^{-2}$ 
		and (b) $n_h = 1.5 \times 10^{13}\,\text{cm}^{-2}$}
	\label{fig:scattering_rates} 
\end{figure}

At 300~K [Fig.~\ref{fig:scattering_rates}], $n$-doping enhances $\tau_{\text{ph-el},\nu\mathbf q}^{-1}$ for LA (0--7.0~THz) and the polar LO$_3$ and LO$_5$ modes; the LO$_3$ rate is about $190$ times the intrinsic $\tau_{\text{ph-ph},\nu\mathbf q}^{-1}$. The corresponding ph-el channels are over an order of magnitude weaker under $p$-doping. 

Under electron doping, intervalley LA damping increasingly dominates over that of ZO$_1$, TO$_3$, and TO$_5$ toward $\mathbf K$ [Fig.~\ref{fig:linewidths}]. The strong intervalley LA coupling (Sec.~\ref{subsubsec:intervalley_EPI}), together with the scattering phase space between the $K$ and $K'$ electron pockets, helps explain this behavior. The linewidth depends on the EPC matrix elements, occupation differences, and energy conservation over the available electronic transitions. The $\Gamma$-centered hole pockets do not support analogous intervalley scattering near $\mathbf q=\mathbf K$. Momentum-resolved inelastic x-ray scattering could test this prediction.

Near $\Gamma$, the calculated LO$_3$ on-shell phonon linewidth parameter exceeds $10^3$~meV under electron doping, indicating exceptionally strong damping that may manifest as pronounced spectral broadening or suppression of the phonon peak. In this regime, the on-shell parameter cannot be interpreted directly as a physical peak width [Eq.~\eqref{eq:phonon_on_shell_damping}].

The low-frequency acoustic phonons near $\Gamma$ contribute substantially to $\kappa_L$ owing to their large mode-specific heat capacities and relatively weak intrinsic ph-ph scattering. Under $n$-doping, the reduction in $\kappa_L$ is dominated by the LA branch, for which the ph-el scattering rates near $\Gamma$ exceed the intrinsic ph-ph rates by up to four orders of magnitude (Sec.~\ref{subsubsec:smallq_EPI}). Notably, the strong intervalley LA coupling discussed in Sec.~\ref{subsubsec:intervalley_EPI} is of relatively little consequence for $\kappa_L$ owing to the smaller group velocities and lower mode-specific heat capacities of the LA phonons near $K$. At 300~K, the intrinsic $\kappa_L$ of 90.6~W\,m$^{-1}$\,K$^{-1}$ decreases to 60.3 and 85.2~W\,m$^{-1}$\,K$^{-1}$ under electron and hole doping, reductions of 33.4\% and 6.0\%, respectively. These values correspond to chemical potentials lying 0.1~eV inside the respective bands ($n=8.6\times10^{13}$ and $p=1.5\times10^{13}$~cm$^{-2}$).

\begin{figure}[htbp]
	\centering
	\includegraphics[width=0.8\linewidth]{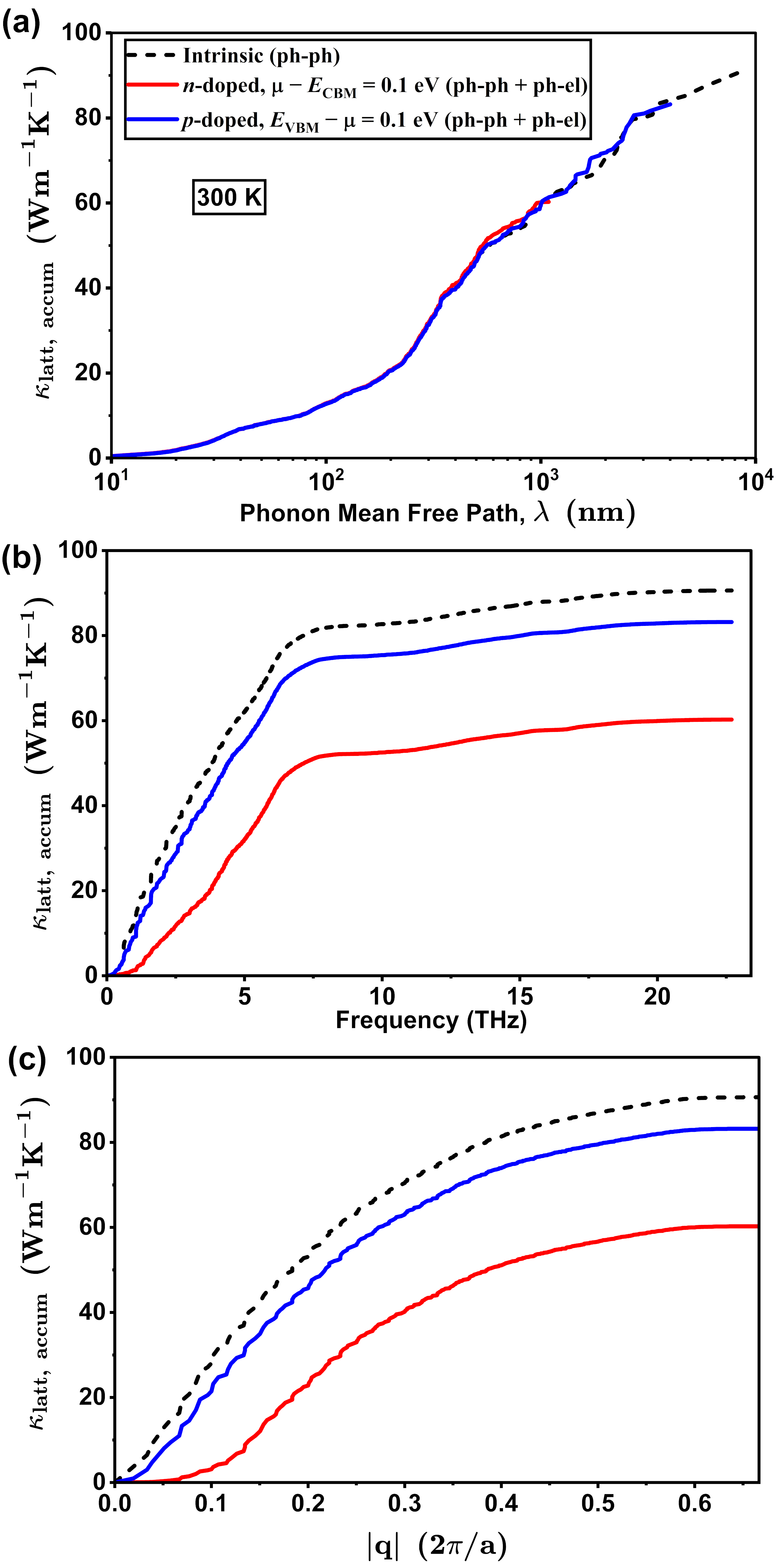} 
	\caption{Cumulative $\kappa_{\mathrm{latt,accum}}$ at 300~K versus (a) phonon mean free path $\lambda$, (b) frequency, and (c) $|\mathbf q|$. Dashed curves: intrinsic ph-ph scattering; solid curves: doped ph-ph plus ph-el scattering. The chemical potential lies 0.1~eV inside the respective band, corresponding to $n=8.6\times10^{13}$~cm$^{-2}$ and $p=1.5\times10^{13}$~cm$^{-2}$.}
	\label{fig:cumulative_kappa}
\end{figure}

The cumulative $\kappa_L$ [Fig.~\ref{fig:cumulative_kappa}(a)] shows that phonons with mean free paths (MFPs) up to $\sim2.4~\mu$m contribute significantly in the undoped monolayer. Electron doping reduces the upper MFP scale to $\sim870$~nm, whereas it remains above $2.3~\mu$m under $p$-doping. The electron-doped suppression is concentrated at low acoustic frequencies and near $\Gamma$ [Fig.~\ref{fig:cumulative_kappa}(b,c)]. The pronounced electron--hole asymmetry can be understood in part from the substantially larger electron effective mass. For a degenerate 2D carrier gas with parabolic dispersion, the intraband electronic scattering phase-space factor entering the phonon linewidth is proportional to $D(E_F)\omega_{\mathbf q\nu}/(v_F|\mathbf q|)$ in the limits $|\mathbf q|\ll k_F$ and $\omega_{\mathbf q\nu}\ll v_F|\mathbf q|$~\cite{Stern1967}. At a fixed chemical-potential offset from the band edge, $D(E_F)\propto |m^*|$ and $v_F\propto |m^*|^{-1/2}$, yielding a $|m^*|^{3/2}$ dependence. The estimated Fermi velocities of electrons and heavy and light holes ($\sim210$, 317, and 419~km/s, respectively) substantially exceed the LA phonon velocity near $\Gamma$. Accounting for the two electron valleys and the two hole bands, the corresponding long-wavelength phase-space factor is approximately 4.8 times larger under electron doping. This difference is accompanied by stronger intravalley LA coupling within the electron pockets and strongly suppressed LA-mediated interband coupling between the hole pockets (Supplemental Material).

\subsection{Cumulant Expansion of the Fan--Migdal Self-Energy: Electronic Spectral Signatures of Polaron Formation}
\label{subsec:cumulant_polaron}
\begin{figure*}[htbp]
	\centering
	\includegraphics[width=0.9\textwidth]{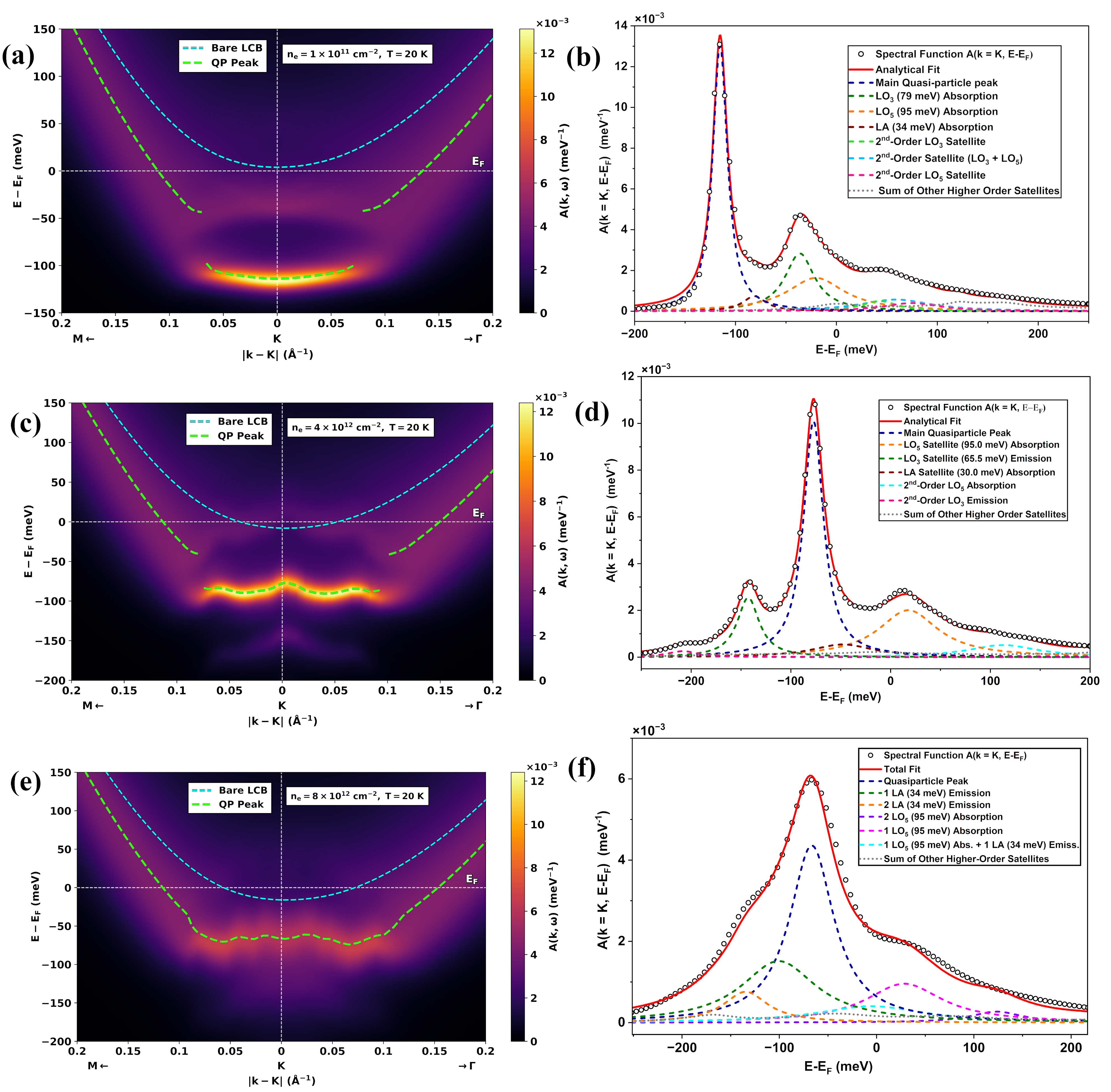}
	\caption{LCB spectral function at 20~K. (a,c,e) Momentum-resolved $A_c(\mathbf k,\omega)$; (b,d,f) spectra at $\mathbf k=\mathbf K$ with Poisson--Lorentz fits. Densities: (a,b) $1\times10^{11}$~cm$^{-2}$, (c,d) $4\times10^{12}$~cm$^{-2}$, and (e,f) $8\times10^{12}$~cm$^{-2}$.}
	\label{fig:LCB_doped}
\end{figure*}

We investigate the doping dependence of the LCB spectral function $A_c(\mathbf k,\omega)$ using the retarded cumulant formalism. The relatively heavy effective mass and the presence of time-reversal-related electron pockets around $K$ and $K'$ make the LCB particularly interesting for examining the spectral signatures of Fr\"ohlich and intervalley acoustic coupling. Given the presence of two strongly polar LO modes, it is of particular interest to examine whether their respective Fr\"ohlich-polaron satellites can be resolved and how the satellite structure evolves as increasing electron doping screens the long-range interaction, while substantial intervalley LA coupling persists. Fig.~\ref{fig:LCB_doped}(b,d,f) shows the LCB spectral functions and corresponding Poisson--Lorentz fits at $\mathbf k=\mathbf K$ for electron concentrations of $1\times10^{11}$, $4\times10^{12}$, and $8\times10^{12}$~cm$^{-2}$. The corresponding spectral functions obtained within the Fan--Migdal approximation are shown in Fig.~S17 of the Supplemental Material.

In the dilute limit, where the Fermi level is 3.93~meV below the CBM at 20~K, satellites appear exclusively on the lower-binding-energy side of the QP peak. At higher carrier densities, satellites emerge at higher binding energies, consistent with predictions for a degenerate electron gas interacting via the Fr\"ohlich mechanism~\cite{Kandolf2022}. However, satellites persist on the lower-binding-energy side of the QP peak. This dual-sided satellite structure contrasts with the zero-temperature lesser/greater cumulant approximation of Kandolf \textit{et al.}~\cite{Kandolf2022}, as our implementation of the retarded cumulant formalism~\cite{Story2014,Verdi2017} retains both the phonon emission and absorption terms of the full finite-temperature Fan--Migdal self-energy.
To characterize the mass enhancement where the polaronic features are prominent, we perform quadratic fits to the bare and renormalized dispersions along $K\rightarrow M$ and $K\rightarrow\Gamma$ within approximately $0.07$~\AA$^{-1}$ of $\mathbf K$ (Sec.~SVII, Supplemental Material). In the dilute limit, the EPI induces a QP energy shift of $\sim118$~meV at $\mathbf K$ and a 51\% mass enhancement, from $0.98\,m_0$ to $1.48\,m_0$ [Fig.~\ref{fig:LCB_doped}(a)]. The phonon satellites account for 63.4\% of the total spectral weight, corresponding to a QP spectral weight of $Z_{\text{total}}\approx0.366$ and an effective Huang--Rhys factor of $S_{\text{total}}=1.006$. The Poisson--Lorentz decomposition indicates predominantly Fr\"ohlich-mediated satellites, with effective Huang--Rhys factors of $S_{\text{LO}_5}=0.480$ and $S_{\text{LO}_3}=0.437$ for the LO$_5$-like ($\sim95$~meV) and LO$_3$-like ($\sim79$~meV) modes, respectively. The intervalley LA mode ($\sim34$~meV) contributes comparatively little ($S_{\text{LA}}=0.090$). It is noteworthy that the Fr\"ohlich coupling to the two strongly polar LO modes gives rise to remarkably well-resolved satellite features in the dilute limit. The accompanying QP energy renormalization and mass enhancement are also characteristic of Fr\"ohlich-polaron formation.

At an intermediate doping of $4\times10^{12}$~cm$^{-2}$, the EPI-induced renormalization inverts the band curvature near $\mathbf K$, generating a ``Mexican hat'' dispersion [Fig.~\ref{fig:LCB_doped}(c)]. The displacement of the band minimum away from $\mathbf K$ renders the conventional scalar effective mass description inadequate. Of particular interest is the separation of the satellite contributions associated with the two strongly polar LO modes onto opposite sides of the QP peak [Fig.~\ref{fig:LCB_doped}(d)]. The higher-binding-energy satellites are associated with the LO$_3$-like branch ($\sim65.5$~meV, $S_{\text{left, LO}_3}\approx0.279$) and, to a lesser extent, the LA mode ($\sim30$~meV, $S_{\text{left, LA}}\approx0.040$), whereas the lower-binding-energy satellite is associated with the LO$_5$-like branch ($\sim95$~meV, $S_{\text{right, LO}_5}\approx0.589$). The satellites retain 59.6\% of the spectral weight ($S_{\text{total}}\approx0.907$, $Z_{\text{total}}\approx0.404$).

At $8\times10^{12}$~cm$^{-2}$, distinct LO$_3$-mediated satellites are no longer resolved, consistent with the increased free-carrier screening of the long-range Fr\"ohlich interaction. The Poisson--Lorentz fit [Fig.~\ref{fig:LCB_doped}(f)] yields a characteristic energy separation of $\sim34$~meV for the higher-binding-energy satellites, close to the energies of LA phonons mediating intervalley scattering between the electron pockets around $K$ and $K'$. The emergence of these satellites, together with the unusually large intervalley LA coupling over an extended momentum range around $K$ (Sec.~\ref{subsubsec:intervalley_EPI}), is indicative of Holstein-polaron formation at higher electron concentrations. Alongside this redistribution of satellite spectral weight, the inverted QP dispersion flattens considerably [Fig.~\ref{fig:LCB_doped}(e)]. Despite the substantial changes in the QP dispersion and the relative contributions of Fr\"ohlich and satellites associated with intervalley acoustic phonons, the total satellite weight obtained from the Poisson--Lorentz decomposition remains close to 60\% across the three electron concentrations, amounting to 61.4\% ($S_{\text{total}}\approx0.952$, $Z_{\text{total}}\approx0.386$) at $8\times10^{12}$~cm$^{-2}$.

At yet higher electron concentrations of $10^{13}$ and $5\times10^{13}$~cm$^{-2}$, it is noteworthy that substantial spectral broadening persists even as the renormalized dispersion approaches that of the bare LCB at $5\times10^{13}$~cm$^{-2}$ (Figs.~S18 and S19, Supplemental Material). The broadening becomes even more pronounced upon increasing the temperature from 20 to 100~K, with the FWHM of the spectral function at $\mathbf k=\mathbf K$ increasing from 144 to 227~meV and from 119 to 192~meV at the respective concentrations (Fig.~S20, Supplemental Material).

Satellite-like features with a characteristic energy spacing close to the LO$_5$ phonon energy are also discernible in the HVB spectral functions of the undoped monolayer (Fig.~S21, Supplemental Material). However, the height of the first satellite is only about 11\% of that of the QP peak, and the satellite features become increasingly difficult to resolve upon hole doping.

\section{Summary, Conclusions, and Outlook}

We present a real-space approach to elucidating the microscopic origins of EPI in 2D materials through a layer- and bond-resolved analysis of phonon-induced perturbing potentials and complex EPC densities. Taking $h$-Sc$_2$B$_2$O$_2$ as a prototype, we relate EPI to chemical bonding, carrier and thermal transport, phonon damping, and polaron formation.

We find strong interlayer coupling between the polar Sc--O stretching mode LO$_3$ and B-localized valence-band-edge states, reminiscent of interfacial EPI in vdW heterostructures \cite{Chen2018_NanoLett,Jin2017_NatPhys,Yang2024_FeSe_STO,Gatti2026_TMD_hBN}. The screened dipolar model reproduces the nearly uniform in-plane lattice-periodic potential near the B plane and accounts almost entirely for the representative intraband EPC. LO$_3$ accounts for over half of the HVB scattering rates near room temperature, demonstrating its importance for hole transport. Scattering by both polar LO modes largely explains the overestimation of mobilities by the ADP approximation. HREELS and vibrational EELS studies of FeSe/SrTiO$_3$ \cite{Zhang2016_FeSe_STO,Yang2024_FeSe_STO} and combined tr-ARPES/tr-XRD studies of FeSe films \cite{Gerber2017_LockIn} motivate analogous investigations within a single monolayer.

For LO$_3$, the screened dipolar model reproduces the lobes and relative phases of the DFPT potential at the ionic Sc and O planes. For the B--B stretching mode LO$_5$, however, the DFPT potential exhibits extended regions of enhanced magnitude and nearly uniform phase within covalent bond interiors. The magnitude of the DFPT--dipolar difference depends sensitively on the bond-parallel relative atomic displacement. Its local approximate phase quadrature with the planar-averaged dipolar potential implies that the bond-interior residual can attain extrema when the dipolar background is nearly zero. Studies of charge and potential responses in Si \cite{Brunin2020_DynamicalQuadrupoles} and tr-XRD studies of phonon-induced charge redistribution in cubic BN and KH$_2$PO$_4$ \cite{Priyadarshi2022_BN,GonzalezVallejo2022_SoftModes} motivate phase-resolved investigations of the bond-interior response. Symmetry and near-symmetry of transition densities, combined with bond-resolved interference, explain why beyond-dipolar contributions largely cancel for the representative intraband transition along $\Gamma\rightarrow K$ but dominate the interband EPC ($\sim330$~meV) along that direction. The particularly strong interband coupling between the two $\Gamma$-centered hole pockets via the B--B stretching LO mode along $\Gamma\rightarrow K$ may motivate studies of phonon-mediated carrier redistribution following photoexcitation, as in MgB$_2$~\cite{Baldini2017_Interband}.

LA-mediated intervalley scattering, forbidden by symmetry at $\mathbf{q}=\mathbf{K}$ in monolayer MoS$_2$ \cite{Kaasbjerg2012}, is exceptionally strong here ($|g|\sim190$~meV near $K$). Contributions from in-plane and out-of-plane atomic displacements reinforce for LA but nearly cancel for TO$_3$ at $K$, despite their common $E'$ symmetry. Contributions from regions exterior to the O planes and adjoining the B sheet also reinforce for LA. Under electron doping, the on-shell LA linewidth parameter becomes comparable to the phonon energy near $K$, suggesting selective broadening or suppression of the LA peak in momentum-resolved inelastic X-ray scattering (IXS). The larger reduction in $\kappa_L$ under electron doping ($\sim33\%$ versus $\sim6\%$ under hole doping) near room temperature for equal band-edge offsets arises primarily from enhanced scattering of heat-carrying LA phonons near $\Gamma$.

Our implementation of the retarded cumulant using the full finite-temperature Fan--Migdal self-energy retains phonon emission and absorption contributions without truncating the multiphonon satellite series. In contrast to weaker HVB satellites, dilute electron doping yields well-resolved Fr\"ohlich-polaron satellites associated with both LO modes, accompanied by a 51\% effective-mass enhancement. At intermediate doping, the renormalized LCB develops a Mexican-hat dispersion, with contributions from the two LO modes appearing on opposite sides of the QP peak. With increasing electron concentration, Lindhard screening of the Fr\"ohlich interaction accompanies spectral-weight redistribution towards intervalley LA satellites ($\sim34$~meV), suggestive of Holstein-polaron formation \cite{Kang2018_NatMat}. Despite changes in QP dispersion and satellite character, the fitted total satellite weight remains close to 60\% across the three concentrations examined by spectral decomposition. Photoemission and inverse photoemission could probe this evolution.

Further experimental considerations are discussed in the Supplemental Material. Our approach establishes a microscopic basis for developing bond-resolved EPC models and interpreting interfacial EPI in layered materials and vdW heterostructures.
\begin{acknowledgments}
    All the authors acknowledge the National Supercomputing Mission (NSM) for providing computing resources of PARAM Siddhi-AI, under the National PARAM Supercomputing Facility (NPSF), C-DAC, Pune and supported by the Ministry of Electronics and Information Technology (MeitY) and Department of Science and Technology (DST), Government of India. The corresponding author (M.S.)
	wants to acknowledge the financial support from Delhi Technological University 
	(DTU) through ``Equipment Matching Grant (EMG)''.
\end{acknowledgments}
\appendix
\section{Theoretical Framework and Transport Equations}
\label{sec:appendix_theory}
\subsection{Reconstruction of the screened two-dimensional dipolar potential}
\label{sec:dipolar_reconstruction}

For the in-plane dipolar contribution, the reconstructed potential is given by~\cite{Deng2021_Dipolar,Ponce2023_2D,Lee2023_EPW}
\begin{equation}
	\begin{split}
		\Delta V_{\mathbf q\nu}^{2D,\mathrm{dip}}(\mathbf r)
		={}&\mathcal N_{\mathbf q\nu}\frac{2\pi}{A}
		\frac{f(q)}{\epsilon_{\mathrm{2D}}(\mathbf q)}
		\sum_{\kappa,\mathbf G_\parallel}^{\prime}
		F(\mathbf Q)
		\\
		&\times\frac{i\widehat{\mathbf Q}\cdot
			[\mathbf Z_\kappa^*\cdot\mathbf u_{\kappa\nu}(\mathbf q)]}
		{\sqrt{M_\kappa}}
		\\
		&\times e^{-Q|z-z_\kappa|}
		\Theta(c/2-|z-z_\kappa|)
		\\
		&\times e^{i\mathbf Q\cdot
			(\mathbf r_\parallel-\boldsymbol\tau_{\kappa,\parallel})},
	\end{split}
	\label{eq:screened_2D_dipolar}
\end{equation}
where $\mathbf Q=\mathbf q+\mathbf G_\parallel$, $Q=|\mathbf Q|$, and the primed sum excludes $\mathbf Q=0$. Here, $A$ is the in-plane unit-cell area, $c$ is the supercell height, and $\boldsymbol\tau_\kappa=(\boldsymbol\tau_{\kappa,\parallel},z_\kappa)$, $M_\kappa$, $\mathbf Z_\kappa^*$, and $\mathbf u_{\kappa\nu}(\mathbf q)$ denote the equilibrium atomic position, mass, Born effective charge tensor, and phonon eigenvector component, respectively. The range-separation function $f(q)=1-\tanh(qL/2)$, with range-separation length $L$, enters the two-dimensional dielectric function as~\cite{Ponce2023_2D}
\begin{equation}
	\epsilon_{\mathrm{2D}}(\mathbf q)
	=1+\frac{2\pi f(q)}{q}
	\mathbf q\cdot\boldsymbol\alpha^{2D}\cdot\mathbf q,
	\label{eq:2D_dielectric_screening}
\end{equation}
where $\boldsymbol\alpha^{2D}$ is the in-plane electronic polarizability and $q=|\mathbf q|$.

The in-plane Fourier transform of the bare Coulomb interaction in two dimensions is proportional to $2\pi e^{-Q|z-z_\kappa|}/Q$. Its in-plane gradient gives the spatial dependence of the dipolar potential in Eq.~\eqref{eq:screened_2D_dipolar}, following the quasi-two-dimensional formulation of Deng \textit{et al.}~\cite{Deng2021_Dipolar}. The truncation factor $\Theta(c/2-|z-z_\kappa|)$ excludes interactions with periodic replicas along the out-of-plane direction.

The in-plane electronic polarizability entering the dielectric function [Eq.~\eqref{eq:2D_dielectric_screening}] is obtained from the high-frequency supercell dielectric tensor as~\cite{Deng2021_Dipolar,Ponce2023_2D}
\begin{equation}
	\boldsymbol\alpha^{2D}=\frac{c}{4\pi}(\boldsymbol\epsilon^\infty_\parallel-\mathbf 1).
	\label{eq:2D_polarizability}
\end{equation}
The range separation and dielectric screening are evaluated at the phonon wave vector $\mathbf q$, while the spatial dependence of the atomic dipolar contributions is retained for individual $\mathbf Q=\mathbf q+\mathbf G_\parallel$ components. The reciprocal-space sum incorporates a Gaussian filter adapted from the procedure described by Lee \textit{et al.}~\cite{Lee2023_EPW},
\begin{equation}
	F(\mathbf Q)=\exp\left[-\frac{\mathbf Q\cdot(\boldsymbol\epsilon^\infty_\parallel)^{-1}\cdot\mathbf Q}{4\alpha_f}\right],
	\label{eq:dipolar_gaussian_filter}
\end{equation}
where $\alpha_f$ is the Gaussian-filter parameter and the sum is restricted to $\mathbf Q\cdot(\boldsymbol\epsilon^\infty_\parallel)^{-1}\cdot\mathbf Q<56\alpha_f$.

The overall prefactor $\mathcal N_{\mathbf q\nu}$, which includes the phonon-frequency-dependent amplitude, is determined by matching the reconstructed dipolar EPC magnitude to the corresponding EPW long-range value for a reference intraband transition, preserving the relative amplitudes and phases of the spatial contributions. Numerical details are provided in the Supplemental Material.

\subsection{Spatial decomposition of complex EPC densities}
\label{sec:spatial_EPC_decomposition}

To compare the spatial phases of the perturbing potentials, we introduce their lattice-periodic representation, $\widetilde{\Delta V}_{\mathbf q\nu}(\mathbf r)=e^{-i\mathbf q\cdot\mathbf r}\Delta V_{\mathbf q\nu}(\mathbf r)$, and define the in-plane-uniform component of the screened dipolar potential as
\begin{equation}
	B_{0,\mathbf q\nu}(z)\equiv\langle\widetilde{\Delta V}_{\mathbf q\nu}^{2D,\mathrm{dip}}\rangle_{xy}
	=\frac{1}{A}\int_A\widetilde{\Delta V}_{\mathbf q\nu}^{2D,\mathrm{dip}}(\mathbf r_\parallel,z)\,d^2\mathbf r_\parallel.
	\label{eq:uniform_dipolar_component}
\end{equation}
This corresponds to the $\mathbf G_\parallel=0$ component of the lattice-periodic dipolar potential. Subtraction of this component alone retains the nonuniform dipolar contributions and therefore differs from the subtraction in Eq.~\eqref{eq:residual_potential}.

The contributions from individual atomic and bond-interstitial regions $\mathcal R$ within a plane at $z$ are evaluated as complex integrals,
\begin{equation}
	I_{mn\nu}^{\mathcal R}(\mathbf k,\mathbf q;z)
	=\int_{\mathcal R}\rho_{mn\nu}(\mathbf k,\mathbf q;\mathbf r_\parallel,z)\,d^2\mathbf r_\parallel.
	\label{eq:regional_EPC}
\end{equation}
Their relative phases govern the interference among regional contributions to $I_{mn\nu}(\mathbf k,\mathbf q;z)$. The spatial partition and numerical integration procedures are specified in the Supplemental Material.

\subsection{Electron--phonon interaction and self-energies}
The EPC matrix elements, $g_{mn\nu}(\mathbf{k}, \mathbf{q}) = \langle \psi_{m\mathbf{k+q}} | \Delta V_{\mathbf q\nu}(\mathbf{r}) | \psi_{n\mathbf{k}} \rangle$, were evaluated on coarse DFT and DFPT grids~\cite{Baroni2001_DFPT,Giustino2017_EPI,Ponce2016}, where $\Delta V_{\mathbf q\nu}(\mathbf{r})$ is the first-order variation of the self-consistent Kohn--Sham potential associated with the phonon mode $\nu$ at wavevector $\mathbf{q}$, including the phonon normalization factor.

\subsubsection{Electron self-energy and carrier transport lifetimes}
The temperature-dependent Fan-Migdal electron self-energy \cite{Fan1951, Migdal1958}, $\Sigma_{n\mathbf{k}}(\omega, T)$, is evaluated as:
\begin{equation}
	\begin{split}
		\Sigma_{n\mathbf{k}}(\omega, T) = \sum_{m\nu} \int_{\text{BZ}} \frac{d\mathbf{q}}{\Omega_{\text{BZ}}} &|g_{mn\nu}(\mathbf{k}, \mathbf{q})|^2 \\
		\times \Bigg[ &\frac{n_{\mathbf{q}\nu}(T) + 1 - f_{m\mathbf{k+q}}}{\omega - \varepsilon_{m\mathbf{k+q}} - \hbar\omega_{\mathbf{q}\nu} - i\eta} \\
		+ &\frac{n_{\mathbf{q}\nu}(T) + f_{m\mathbf{k+q}}}{\omega - \varepsilon_{m\mathbf{k+q}} + \hbar\omega_{\mathbf{q}\nu} - i\eta} \Bigg]
	\end{split}
	\label{eq:fan_migdal_self_energy}
\end{equation}
where $n_{\mathbf{q}\nu}(T)$ and $f_{m\mathbf{k+q}}$ are the Bose-Einstein and Fermi-Dirac distribution functions, $\omega_{\mathbf{q}\nu}$ is the phonon angular frequency, and $\eta$ is the broadening parameter. For Boltzmann carrier transport within the relaxation-time approximation (RTA), state-resolved lifetimes ($\tau_{n\mathbf{k}}^{\text{e-ph}}$) are obtained from the on-shell imaginary part~\cite{Giustino2017_EPI,Lee2023_EPW} via $1/\tau_{n\mathbf{k}}^{\text{e-ph}} = \frac{2}{\hbar} \text{Im}\,\Sigma_{n\mathbf{k}}(\varepsilon_{n\mathbf{k}}, T)$.

\subsubsection{Phonon self-energy and linewidth broadening}
The energy-valued on-shell damping parameter is obtained from the imaginary part of the retarded phonon self-energy $\Pi^R_{\mathbf q\nu}(\omega,T)$~\cite{Giustino2017_EPI,Lee2023_EPW}:
\begin{equation}
	\Gamma^{\mathrm{on\mbox{-}shell}}_{\mathbf q\nu}(T)=-2\,\mathrm{Im}\,\Pi^R_{\mathbf q\nu}(\hbar\omega_{\mathbf q\nu},T).
	\label{eq:phonon_on_shell_damping}
\end{equation}
The linewidth parameter $\hbar\gamma_\nu(\mathbf q)$ reported in the Results corresponds to $\Gamma^{\mathrm{on\mbox{-}shell}}_{\mathbf q\nu}/2$, conventionally interpreted as the phonon half width at half maximum in the weak-damping regime. The on-shell evaluations used $60\times60\times1$ $\mathbf{k}$-/$\mathbf{q}$-grids \cite{Liao2015_Combined, Liu2020_MoS2, Wang2022_MXene}.

\subsection{Carrier and phonon transport frameworks}
Temperature-dependent carrier mobility $\mu$ was evaluated by solving the linearized BTE within the RTA using \textsc{EPW} \cite{Ponce2018}:
\begin{equation}
	\begin{split}
		\mu_{\alpha\beta}(T) = \frac{-e}{n_{\text{c}}\Omega} \sum_{n} \int_{\text{BZ}} &\frac{d\mathbf{k}}{\Omega_{\text{BZ}}} v_{n\mathbf{k},\alpha} v_{n\mathbf{k},\beta} \\
		\times &\tau_{n\mathbf{k}}^{\text{e-ph}}(\varepsilon_{n\mathbf{k}}, T) \frac{\partial f_{n\mathbf{k}}}{\partial \varepsilon}
	\end{split}
\end{equation}
where $n_{\text{c}}$ is the carrier concentration per unit volume, $\Omega$ is unit cell volume, $v_{n\mathbf{k}}$ are electron group velocities, and $\partial f_{n\mathbf{k}} / \partial \varepsilon$ is the energy derivative of the Fermi-Dirac distribution. Lattice thermal transport was evaluated using the linearized Peierls--Boltzmann transport equation under the single-mode relaxation time approximation (SMRT)~\cite{Ziman2001,Togo2015_phono3py,Togo2023}:
\begin{equation}
	\kappa_{\text{L},\alpha\beta}(T) = \frac{1}{\Omega N_{\mathbf{q}}} \sum_{\mathbf{q}\nu} C_{\mathbf{q}\nu}(T) v_{\mathbf{q}\nu,\alpha} v_{\mathbf{q}\nu,\beta} \, \tau_{\mathbf{q}\nu}(T)
\end{equation}
where $N_{\mathbf{q}}$ is the total number of $\mathbf{q}$ points in the full BZ, $C_{\mathbf{q}\nu}$ is heat capacity, $v_{\mathbf{q}\nu}$ are phonon group velocities, and $\tau_{\mathbf{q}\nu}$ is the total mode lifetime.

\bibliographystyle{apsrev4-2}
	\makeatletter
    \immediate\write\@auxout{\string\citation{PRBTitleControl}}
    \makeatother
	\bibliography{references}
	
\end{document}